\documentclass{IEEEoj}

\usepackage[hidelinks]{hyperref}
\usepackage{cite}
\usepackage{amsmath,amssymb,amsfonts}
\usepackage{bm}
\usepackage{graphicx}
\usepackage{textcomp}
\usepackage{xcolor}

\usepackage{algorithm}
\usepackage{algpseudocode}

\usepackage{comment}
\usepackage[normalem]{ulem}
\usepackage[caption=false,font=footnotesize]{subfig}
\usepackage{multirow}
\usepackage[hidelinks]{hyperref}

\usepackage{array}
\usepackage{booktabs}
\usepackage{pifont}

\algrenewcommand\alglinenumber[1]{\scriptsize #1:}
\algrenewcommand\algorithmicrequire{\textbf{Input:}}
\algrenewcommand\algorithmicensure{\textbf{Output:}}

\newcommand{\orcidiconAZB}{%
\href{https://orcid.org/0009-0003-0514-9090}{%
\raisebox{-0.2ex}{\includegraphics[height=1.5ex]{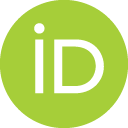}}%
}}

\newcommand{\orcidiconBasar}{%
\href{https://orcid.org/0000-0001-5566-2392}{%
\raisebox{-0.2ex}{\includegraphics[height=1.5ex]{Images/orcid.png}}%
}}

\def\BibTeX{{\rm B\kern-.05em{\sc i\kern-.025em b}\kern-.08em
    T\kern-.1667em\lower.7ex\hbox{E}\kern-.125emX}}
\AtBeginDocument{\definecolor{ojcolor}{cmyk}{0.93,0.59,0.15,0.02}}
\def\OJlogo{\vspace{-4pt}\hskip-4pt\includegraphics[height=18pt]{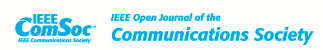}}
\providecommand{\jvol}[1]{}
\providecommand{\pubyear}[1]{}
\providecommand{\receiveddate}[1]{}
\providecommand{\accepteddate}[1]{}
\providecommand{\publisheddate}[1]{}
\providecommand{\currentdate}[1]{}
\providecommand{\doiinfo}[1]{}
\providecommand{\authornote}[1]{\thanks{#1}}
\begin{document}
\makeatletter\let\@revised\@empty\makeatother
\jvol{8}
\pubyear{2027}
\receiveddate{16 November 2026}
\accepteddate{1 December 2026}
\publisheddate{4 December 2026}
\currentdate{17 December 2026}
\doiinfo{OJCOMS.2026.3760542}

\title{A Lightweight Physical Layer Security Scheme for OFDM-Based IoT Systems}

\author{Adil Z.~Babar\orcidiconAZB\IEEEauthorrefmark{1} \IEEEmembership{(Student Member, IEEE)} and Ertugrul Basar
\orcidiconBasar\IEEEauthorrefmark{1,2} \IEEEmembership{(Fellow, IEEE)}}
\affil{Department of Electrical and Electronics Engineering, Ko\c{c} University,  34450  Istanbul, T\"urkiye}
\affil{Tampere Wireless Research Centre, Department of Electrical Engineering, Tampere University,
33720 Tampere, Finland}
\corresp{CORRESPONDING AUTHOR: E. Basar (e-mail: ertugrul.basar@tuni.fi)}
\authornote{This work was supported by the Scientific and Technological Research Council of T\"{u}rkiye (T\"{U}B\.{I}TAK) under Project 124E419.}

\begin{abstract}
Secure multicarrier transmission for resource constrained Internet of Things (IoT) systems requires mechanisms that improve reliability and confidentiality without introducing high computational or hardware overhead. To this end, this paper proposes a lightweight physical layer security (PLS) scheme for single-input single-output (SISO) orthogonal frequency division multiplexing (OFDM) systems over frequency selective Rayleigh fading channels. The proposed transceiver integrates {channel state information (CSI)-based seed extraction}, {seed-controlled permuted Walsh-Hadamard transform (P-WHT)}  spreading, and subcarrier index permutation before the inverse fast Fourier transform (IFFT). {Bob's and Eve's post-processing signal-to-interference-plus-noise ratios (SINRs) are derived, their average $M$-ary quadrature amplitude modulation (QAM) bit error probability (BEP) is evaluated semi-analytically via an inverse Gaussian fit, and the secrecy outage probability (SOP) is assessed under the assumed model.}
 Computer simulations show significant reliability gains over conventional OFDM and other representative  PLS benchmarks, while a passive, spatially decorrelated eavesdropper with a mismatched CSI-derived seed exhibits near-random detection behavior. {Our analysis also quantifies seed leakage to a spatially correlated and more sophisticated eavesdropper exploiting public reconciliation syndromes and assesses implementation cost.}
\end{abstract}

\begin{IEEEkeywords}
Internet of Things (IoT), orthogonal frequency division multiplexing (OFDM), physical layer security (PLS), Walsh-Hadamard transform (WHT), 6G. 
\end{IEEEkeywords}

\maketitle

\section{INTRODUCTION}
\IEEEPARstart{T}{he} broadcast nature of wireless channels inherently exposes transmitted signals to interception and unauthorized access, underscoring the necessity for advanced security mechanisms to ensure data confidentiality and safeguard against eavesdropping.
Conventional higher layer cryptographic schemes remain essential for end-to-end security; however, their associated key generation, distribution, storage, refresh, and revocation procedures may introduce non negligible signaling, processing, and energy overheads in resource constrained Internet of Things (IoT) devices. This issue becomes more pronounced in massive machine type communications (mMTC) scenarios envisioned for 5G and 6G networks, where a large number of low power devices must communicate under stringent energy and complexity constraints\cite{IoTmmTC_Security_10387440}. Beyond conventional computational security, physics based key distribution/exchange has been explored as a route toward unconditionally secure communication, e.g., via Kirchhoff-law-Johnson-noise (KLJN) and quantum key distribution approaches \cite{Basar2026_QuantumStatisticalPhysicalSecrecy}, \cite{Basar_EngReports_2024_KirchhoffJohnson}. However, many IoT deployments require security mechanisms that can be embedded into the physical layer waveform with minimal hardware modification and low computational overhead.

These considerations motivate lightweight, low complexity protection at the physical layer. Foundational information-theoretic concepts, such as secrecy capacity and wiretap channel models, provide key insights into physical layer security (PLS). By exploiting channel randomness, reciprocity, and spatial selectivity, PLS aims to degrade the eavesdropper’s received signal quality while maintaining reliable communication for legitimate users. Representative techniques include artificial noise (AN) injection \cite{AN_Survey_2025_11165338}, secrecy beamforming and precoding\mbox{\cite{Beamforming_2025_10713274, Precoding_2018_8315053}}, index and constellation randomization\mbox{\cite{XOR_BenchMark_8689193, PLS_IoT_2023_salman2023pls,Const_Tek2026_MultiDimensionalConstellationRotation, Chaotic_Constellation_2018_8246583, ConstellationRotation_Benchmark_5606266}}, noise-driven secure communications\cite{Noise_Prencuva2026_CASNoiseMod},\cite{Noise_Altun2026_QuadratureNoiseModulation}, as well as channel driven key extraction\cite{KeyGeneration_202410668838}. Notably, keyless PLS approaches dynamically exploit instantaneous or statistical channel state information (CSI) to tailor transmitted waveforms, thereby embedding security inherently into the physical layer signal design\cite{Keyless_PLS_2022kumar2022key}.

Orthogonal frequency division multiplexing (OFDM) is the de facto multicarrier waveform in contemporary systems and is expected to remain central in forthcoming wireless standards; consequently, numerous works have examined OFDM-centric PLS mechanisms. Following the higher level taxonomy in \cite{OFDM_SIS_Ertugrul_8093591}, these methods fall into four broad classes: (i) key-aided approaches (e.g., channel-driven key extraction and lightweight keying of indices/symbols), (ii) adaptive transmission based on CSI (secrecy precoding/beamforming, power-rate adaptation, subcarrier/user scheduling), (iii) AN injection, and (iv) impairment-assisted designs that exploit or emulate transceiver nonidealities (e.g., phase noise, I/Q imbalance, CFO) to degrade the eavesdropper. 

\subsection{RELATED WORKS}

PLS schemes for OFDM systems are typically implemented either in the frequency domain, i.e., prior to the inverse fast Fourier transform (IFFT) operation, or in the time domain, i.e., after the IFFT operation. Examples of these two approaches include chaos based constellation mapping \cite{QAM_roation_2018_sultan2018dynamic} and time-domain scrambling \cite{OFDM_TimeDomain_Scrambling6692745}, respectively. 
Beyond these canonical approaches, several studies have also introduced pseudo-randomization of OFDM numerology parameters, such as fast Fourier transform (FFT) size and cyclic-prefix (CP) length, to hinder synchronization and subcarrier tracking at eavesdroppers.

Recent works have explored hybrid and environment aware PLS techniques. For instance, reconfigurable intelligent surfaces (RISs) have been integrated with OFDM to enhance secrecy performance \cite{IRS_OFDM_wang2023intelligent}, while OFDM-based PLS frameworks have been adapted for IoT networks to meet lightweight and low complexity requirements \cite{IoT_OFDM_PLS_PLSSCS_2020liu2020physical}.
In addition, CSI-driven subcarrier index selection has been proposed as a means to reinforce link confidentiality by dynamically varying active subcarrier patterns \cite{OFDM_SIS_Ertugrul_8093591}. A multi-level PLS framework combining CSI-dependent symbol-phase rotation with amplitude randomization is investigated in \cite{PLS_IoT_2023_salman2023pls}, where each symbol experiences both channel induced phase distortion and receiver specific amplitude variation.
A comprehensive overview of OFDM-PLS strategies and trends can be found in survey papers \cite{Survey_PLSTechniques_2019_8509094,Survey_OFDM_PLS_melki2019survey,Survey_PLS_irram2022physical}.

While OFDM offers high spectral efficiency and robustness against multipath effects, it also suffers from inherent drawbacks, such as a high peak-to-average power ratio (PAPR), and is sensitive to synchronization errors and Doppler-induced intercarrier interference (ICI) \cite{TekBasar_TVT_2025_AFDM}. These drawbacks impose stringent requirements on power amplifiers, often leading to reduced power efficiency.  To overcome these challenges, several precoding techniques have been investigated, among which the Walsh-Hadamard transform (WHT) has shown promising results\cite{WHT_OFDM_1_2017_7814219,WHT_OFDM_2_2002_1040588,WHT_OFDM_3_2011_6006541,WHT_OFDM_4_2006_4022697}. When applied before the IFFT, the WHT distributes signal energy more evenly across subcarriers, thereby enhancing robustness in frequency selective channels and significantly improving overall system performance \cite{WHT_OFDM_Precoder_Advantages_2000dlugaszewski2000wht}.

Beyond performance improvement, chaotic WHT has been investigated as a lightweight encryption and obfuscation layer. In \cite{C-WHT_OFDM_PON_2017hajomer2017chaotic}, digital sequences generated by a three-dimensional (3D) hyper-chaotic system are used to drive pseudorandom permutations of the WHT matrix in an OFDM passive optical network (OFDM-PON) system, yielding a large key space and enhanced confidentiality with negligible computational overhead.

{Table~\ref{tab:positioning} compares the proposed scheme with representative PLS schemes from the literature in terms of secret establishment, waveform protection, security evaluation, reliability, and implementation cost. The schemes are grouped according to whether protection relies on CSI based transformation, a pre-shared key, or a key/secret extracted from reciprocal CSI.}

\begin{table*}[!t]

\centering
\providecommand{\yes}{\ding{51}}\providecommand{\no}{\ding{55}}
\caption{Comparison with representative PLS schemes, grouped by secret source (\yes: included; \no: not included or not reported).}
\label{tab:positioning}
\scriptsize
\renewcommand{\arraystretch}{0.95}
\setlength{\tabcolsep}{1.1pt}
\begin{tabular}{@{}>{\raggedright\arraybackslash}p{1.9in}*{15}{>{\centering\arraybackslash}p{0.27in}}>{\centering\arraybackslash}p{0.32in}@{}}
\toprule
& \multicolumn{5}{c}{\shortstack{\textbf{}\\\textbf{CSI-adaptive}\\\textbf{(No Key)}}} & \multicolumn{5}{c}{\shortstack{\textbf{Pre-shared Key }\\\textbf{(assumed)}}} & \multicolumn{5}{c}{\shortstack{\textbf{Key extracted}\\\textbf{(from the CSI)}}} & \\
\cmidrule(lr){2-6}\cmidrule(lr){7-11}\cmidrule(lr){12-16}
\textbf{Property} & \cite{XOR_BenchMark_8689193} & \cite{PLS_IoT_2023_salman2023pls} & \cite{OFDM_SIS_Ertugrul_8093591} & \cite{DRL_MIMOOFDM_Wu2026_DCN} & \cite{OFDMIM_AN_Cheng2023_SPL} & \cite{SecureOFDM_Precoding_Samara2021_CL} & \cite{C-WHT_OFDM_PON_2017hajomer2017chaotic} & \cite{TFP_OFDMDCSK_Qi2026_TVT} & \cite{MIMOOFDM_Chaotic_Hasan2023_Access} & \cite{Encrypted_OFDM_Mohammed_2024} & \cite{TekBasar_TVT_2025_AFDM} & \cite{OFDM_CMO_Bang2020_Access} & \cite{OFDM_NonReconciled_Song2022_IETC} & \cite{Phase_Yuan2024_MultisubcarrierPhaseDifference} & \cite{PKG_StaticIoT_Huan2026_CommEng} & \shortstack{\textbf{This}\\\textbf{work}}\\
\midrule
\multicolumn{17}{@{}l}{\textit{(a) Secret establishment}}\\
Key extracted from the reciprocal CSI & \no & \no & \no & \no & \no & \no & \no & \no & \no & \no & \yes & \yes & \yes & \yes & \yes & \yes\\
Key reconciliation & \no & \no & \no & \no & \no & \no & \no & \no & \no & \no & \no & \yes & \no & \yes & \yes & \yes\\
Privacy amplification & \no & \no & \no & \no & \no & \no & \no & \no & \no & \no & \no & \no & \no & \no & \yes & \yes\\
\addlinespace[3pt]
\multicolumn{17}{@{}l}{\textit{(b) Waveform protection}}\\
Symbol spreading, precoding or obfuscation & \no & \yes & \no & \no & \no & \yes & \yes & \yes & \yes & \yes & \yes & \no & \no & \no & \no & \yes\\
Subcarrier permutation or selection & \yes & \no & \yes & \no & \no & \no & \no & \yes & \no & \no & \no & \no & \yes & \no & \no & \yes\\
Waveform controlled by the reconciled key & \no & \no & \no & \no & \no & \no & \no & \no & \no & \no & \no & \yes & \no & \no & \no & \yes\\
\addlinespace[3pt]
\multicolumn{17}{@{}l}{\textit{(c) Security evaluation}}\\
Key randomness tested (NIST suite) & \no & \no & \no & \no & \no & \no & \no & \no & \no & \no & \no & \no & \yes & \yes & \yes & \yes\\
Key entropy or leakage to Eve & \no & \yes & \no & \no & \no & \no & \no & \yes & \no & \yes & \no & \no & \no & \no & \yes & \yes\\
Reconciliation leakage charged to the key & \no & \no & \no & \no & \no & \no & \no & \no & \no & \no & \no & \no & \no & \no & \no & \yes\\
Correlated or nearby Eve & \no & \yes & \no & \yes & \no & \no & \no & \no & \no & \no & \no & \no & \no & \yes & \yes & \yes\\
Brute-force (key-space) analysis & \no & \no & \yes & \no & \no & \yes & \yes & \no & \yes & \yes & \yes & \yes & \no & \no & \no & \yes\\
Eavesdropper BER analysis & \yes & \yes & \yes & \no & \yes & \yes & \yes & \yes & \yes & \yes & \yes & \yes & \no & \no & \no & \yes\\
SOP or secrecy rate & \no & \no & \yes & \yes & \yes & \yes & \no & \yes & \no & \no & \no & \no & \no & \no & \no & \yes\\
\addlinespace[3pt]
\multicolumn{17}{@{}l}{\textit{(d) Reliability and cost analysis}}\\
Analytical error-performance analysis & \no & \yes & \yes & \no & \yes & \no & \no & \yes & \no & \yes & \no & \yes & \yes & \no & \no & \yes\\
Sensitivity to CSI estimation error & \no & \yes & \no & \no & \no & \no & \no & \no & \no & \yes & \yes & \yes & \yes & \no & \no & \yes\\
Operation counts or complexity order & \no & \no & \no & \yes & \yes & \yes & \yes & \yes & \yes & \yes & \yes & \no & \yes & \no & \yes & \yes\\
Processing time or memory measured & \no & \no & \no & \no & \no & \no & \no & \no & \no & \no & \no & \no & \no & \no & \no & \yes\\
Secret-establishment overhead quantified & \no & \no & \no & \no & \no & \no & \no & \no & \no & \no & \no & \no & \no & \no & \yes & \yes\\
\bottomrule
\end{tabular}
\end{table*}

\subsection{MOTIVATION AND CONTRIBUTIONS}

{Resource-constrained IoT devices motivate lightweight PLS designs that improve reliability under fading and provide confidentiality without pre-shared keys. To the best of the authors' knowledge, this is the first OFDM-PLS framework in which a reconciled and privacy-amplified CSI-derived session seed controls the pre-IFFT waveform transformation in a \textit{unified low-complexity design}. The building blocks adopted from prior works are re-engineered for resource-constrained operation, and the public information revealed during seed establishment is explicitly accounted for. The main contributions of this paper are as follows:}

\begin{itemize}

\item {We propose a seed extraction method for imperfect reciprocal CSI, in which smoothing and phase sanitization suppress estimation noise and phase distortion, quantization requires no information exchange, and reliability-aided syndrome reconciliation discloses only the syndromes to the hash-based privacy amplification (PA) stage.}

\item {We design a seed-controlled pre-IFFT transformation combining permuted WHT (P-WHT) spreading along with subcarrier index permutation. Spreading provides frequency diversity for the legitimate receiver (Bob), while seed mismatch induces residual interference at the eavesdropper (Eve). The transformation preserves OFDM's  $\mathcal{O}(N\log_2 N)$ complexity order.}

\item {We derive the effective signal-to-interference-plus-noise ratio (SINR) expressions for Bob and Eve, evaluate the bit error probability (BEP) of $M$-ary quadrature amplitude modulation (QAM) semi-analytically using a fitted inverse Gaussian (IG) model of Bob's SINR, and assess a receiver-specific secrecy outage probability (SOP).}

\item {We evaluate the seed agreement, yield, and randomness of reconciled bits, together with conditional min-entropy and leakage estimates used to assess the seed-length budget after accounting for public syndromes. Under Kerckhoffs' principle, we consider a correlated Eve that runs the same seed extraction on her CSI using the public syndromes, and evaluate her seed recovery rate, bit error rate (BER), and SOP against the channel correlation.}

\item {We compare the cost of the proposed scheme with the benchmark schemes in terms of operation counts, software processing time, and memory requirements, including seed establishment overhead and its effect on net spectral efficiency.}

\end{itemize}

\subsection{ORGANIZATION}
The remainder of the paper is organized as follows. Section~\ref{sec:SystemModel} describes the system model and relevant preliminaries. Section~\ref{sec:PLS_scheme} presents the proposed low complexity PLS scheme, which includes CSI-based seed extraction, pseudorandom noise (PN)-sequence generation, transmitter processing, channel propagation, and receiver processing.  {Section~\ref{sec:Analysis} presents the effective SINR models, semi-analytical BEP evaluation, and receiver-specific SOP  estimation.}  Section~\ref{sec:Perf} provides simulation results, including CSI-based seed validation, BER and secrecy performance, seed establishment overhead, and security analysis. Finally, Section~\ref{sec:Conclusion} concludes the paper.

\subsection{NOTATION}

Bold lowercase ($\mathbf{x}$) and uppercase ($\mathbf{A}$) letters denote vectors and matrices, respectively; scalars are plain letters (e.g., $x$). 
For a matrix $\mathbf{A}$, $[\mathbf{A}]_{i,j}$ denotes its $(i,j)$th entry. 
Operators $(\cdot)^*$, $(\cdot)^T$, and $(\cdot)^H$ denote complex conjugation, transpose, and Hermitian (conjugate transpose), respectively. 
The symbol $*$ denotes linear convolution;
the absolute value, Euclidean norm, and Hadamard (element-wise) product are given by $|\cdot|$, $\|\cdot\|$, and $\circ$ respectively. 
The identity matrix of size $N$ is $\bm{I}_N$. 
The expectation and variance operators are $\mathbb{E}\{\cdot\}$ and $\operatorname{Var}\{\cdot\}$. 
 $\mathcal{O}(\cdot)$ denotes Big-O notation used to express asymptotic complexity.
Non-negative integers are represented as $\mathbb{Z}_+$; the set of complex matrices of dimension $m \times n$ is denoted by $\mathbb{C}^{m \times n}$. The operator \(\angle(\cdot)\) denotes the phase of a complex argument in \((-\pi,\pi]\), while \(\operatorname{unwrap}(\cdot)\) denotes the phase-unwrapping operation applied to an ordered phase sequence to remove artificial \(2\pi\) discontinuities.
The floor and modulo operations are $\lfloor \cdot \rfloor$ and $a \bmod b$. The operator $\operatorname{enc}(\cdot)$ denotes a fixed length binary encoding, and $\parallel$ denotes concatenation. The complex Gaussian distribution with mean $\mu$ and variance $\sigma^2$ is denoted by $\mathcal{CN}(\mu, \sigma^2)$, while the real valued Gaussian distribution with the same parameters is denoted by $\mathcal{N}(\mu, \sigma^2)$.
$IG(\mu,\lambda)$ denotes the IG distribution with mean $\mu$ and shape $\lambda$. 
The moment-generating function (MGF) of a nonnegative random variable $X$ is $M_X(t)=\mathbb{E}\{e^{tX}\}$. 

\begin{figure}[!t]
  \begin{center}
    \includegraphics[width=3in, height=3in]{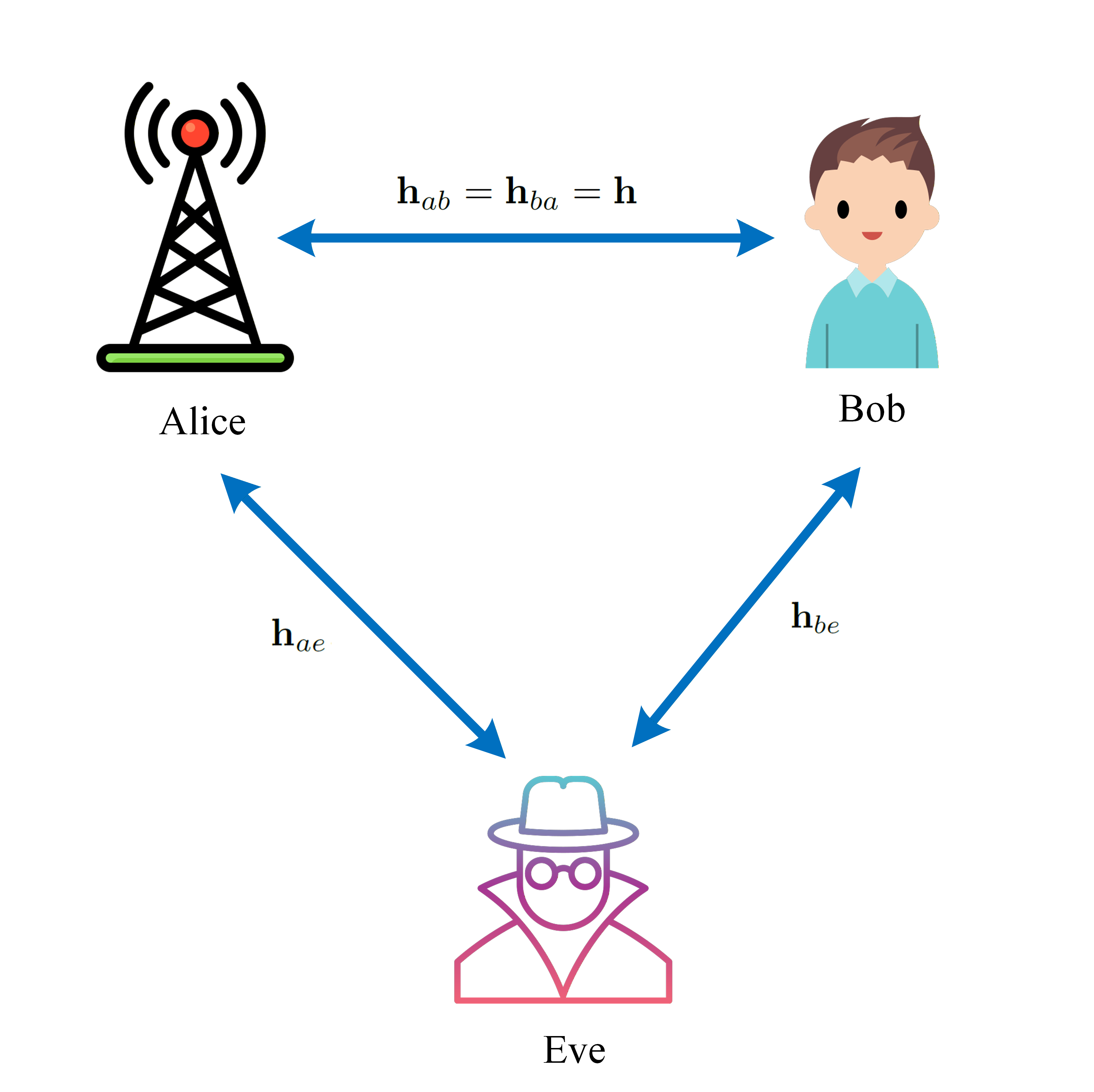}
    \caption{Generic system model for a PLS scheme  in time division duplexing (TDD) mode.}
    \label{Fig-1 PLS}
  \end{center}
\end{figure}

\section{SYSTEM MODEL \& PRELIMINARIES}
\label{sec:SystemModel}

In this section, the adopted system model, along with the underlying assumptions are given. A  single-input single-output (SISO) wiretap OFDM system is considered, as illustrated in Fig.~\ref{Fig-1 PLS}. The wiretap channel follows the classic Wyner model \cite{Wyner-Wiretap}, in which the legitimate transmitter (Tx), Alice, communicates with an intended receiver (Rx), Bob, in the presence of a passive eavesdropper, Eve, who attempts to intercept the transmitted signal. The system operates under a time division duplexing  (TDD) protocol. 

Let $N$ denote the number of OFDM subcarriers and $M$ the modulation order, where $M$-QAM is employed. Accordingly, the number of bits per OFDM symbol is given by $\mathcal{K} = N \log_2(M)$ while the uncoded spectral efficiency (in bits/s/Hz) is expressed as $\eta = \log_2(M)$, ignoring CP and pilot/guard-subcarrier overhead.

In each OFDM symbol interval, Alice collects $\mathcal{K}$ information bits intended for Bob and maps them onto an $N$-dimensional $M$-QAM symbol vector $\mathbf{s} \in \mathbb{C}^{N \times 1}$. For the conventional OFDM, $\mathbf{s}$ is directly applied to the $N$-point IFFT, whereas in the proposed PLS scheme $\mathbf{s}$ is additionally processed by the waveform transformation blocks described in Section~\ref{sec:PLS_scheme}. In both cases, the resulting frequency domain vector is converted to the time domain via an $N$-point IFFT, yielding the time domain OFDM symbol $\mathbf{x} \in \mathbb{C}^{N \times 1}$. A  CP of length $L_{\mathrm{cp}}$ is then prepended to form the CP-appended transmit vector $\mathbf{x}_{\mathrm{cp}} \in \mathbb{C}^{(N + L_{\mathrm{cp}}) \times 1}$, which is transmitted over the wireless channel and observed by both Bob and Eve.

In the proposed scheme, a frequency selective Rayleigh fading channel is considered, modeled with $L$ independent and identically distributed (i.i.d.) taps having equal average power. As Eve is passive, Alice lacks any CSI regarding her link. In the baseline model, Alice and Bob observe reciprocal channels within the coherence interval, while Eve’s independent channel leads to a mismatched seed. If Eve's observations become strongly correlated with Bob's channel, the entropy advantage of the CSI-derived seed may decrease, {weakening the protection provided by seed mismatch and} {reducing the advantage over Eve under the adopted {receiver} model,  as evaluated in Section~\ref{sec:Perf}-\ref{ssec:keyspace_security}}.

The time domain impulse response is denoted by $\mathbf{h}$ and modeled as
\[
\mathbf{h} = \left[ h_1, \ldots, h_{\ell}, \ldots, h_L \right]^T \in \mathbb{C}^{L \times 1},
\]
where $h_{\ell} \sim \mathcal{CN}(0, 1/L)$. Its frequency domain counterpart is denoted by $\mathbf{h}^{F}$ and is given by
\[
\mathbf{h}^{F} = \left[ h_{1}^{F}, \ldots, h_{k}^{F}, \ldots, h_{N}^{F} \right]^T \in \mathbb{C}^{N \times 1},
\]
where the frequency domain coefficients are identically distributed as $h_k^{F}\sim\mathcal{CN}(0,1)$ for all $k$, but are generally correlated across subcarriers for $L<N$, with reduced correlation as $L$ increases.
The Alice-Bob channel taps, identical due to the TDD-based channel reciprocity, are represented as $\mathbf{h}_{ab} = \mathbf{h}_{ba} = \mathbf{h} \in \mathbb{C}^{L \times 1}$. While, the Alice-Eve and Bob-Eve channel vectors are denoted by $\mathbf{h}_{ae},\;\mathbf{h}_{be} \in \mathbb{C}^{L \times 1}$, respectively. {In the baseline model, $\mathbf{h}_{ae}$ is independent of $\mathbf{h}$. For an Eve close to Bob, the correlated model $\mathbf{h}_{ae}=\psi\mathbf{h}+\sqrt{1-\psi^{2}}\,\mathbf{v}$ is also considered~\cite{Eve_Correlated_9270035}, where $\psi\in[0,1]$ is the correlation coefficient between the Alice-Eve and Alice-Bob channel taps. Here, $\mathbf{v}\in\mathbb{C}^{L\times1}$ has i.i.d.\ $\mathcal{CN}(0,1/L)$ entries and is independent of $\mathbf{h}$, and the factor $\sqrt{1-\psi^{2}}$ keeps the average power of $\mathbf{h}_{ae}$ equal to that of $\mathbf{h}$. Hence, $\psi=0$ gives the baseline model, and $\psi=1$ gives $\mathbf{h}_{ae}=\mathbf{h}$.}
The corresponding frequency domain channel matrix is defined as
$\mathbf{H}^{F}\in \mathbb{C}^{N \times N}$,
a diagonal matrix whose diagonal entries are the subcarrier gains stored in $\mathbf{h}^{F}$.

\color{black}

The noise is modeled as the samples of a  zero-mean, complex additive white Gaussian noise (AWGN) process. The time domain noise vectors corresponding to Bob and Eve are denoted by $\mathbf{w}_{b}$ and $\mathbf{w}_{e}$, respectively, with associated variances $\sigma_b^2$ and $\sigma_e^2$. Their frequency domain counterparts, obtained via the discrete Fourier transform (DFT), are represented by $\tilde{\mathbf{w}}_b$ and $\tilde{\mathbf{w}}_e$.

Under TDD, Alice and Bob exchange pilots within a coherence interval to estimate reciprocal frequency-domain CSI over the probed subcarriers before protected data transmission. Seed extraction uses phase processing, quantization, and reconciliation to address CSI differences caused by receiver noise, hardware non-reciprocity, and estimation errors. For the BER versus signal-to-noise ratio (SNR) analysis of the protected data transmission, it is assumed that the CSI-based seed generation is successful and that Bob has the required channel knowledge for one-tap  minimum mean square error (MMSE) equalization. If reconciliation fails or the accepted
pre-seed yield is insufficient, the coherence block must be
discarded or re-probed; this cost is excluded from the BER analysis and quantified in Section~\ref{sec:Perf}-\ref{ssec:seed_overhead}.

\begin{figure*}[!t]
  \begin{center}
  \includegraphics[width=\textwidth]{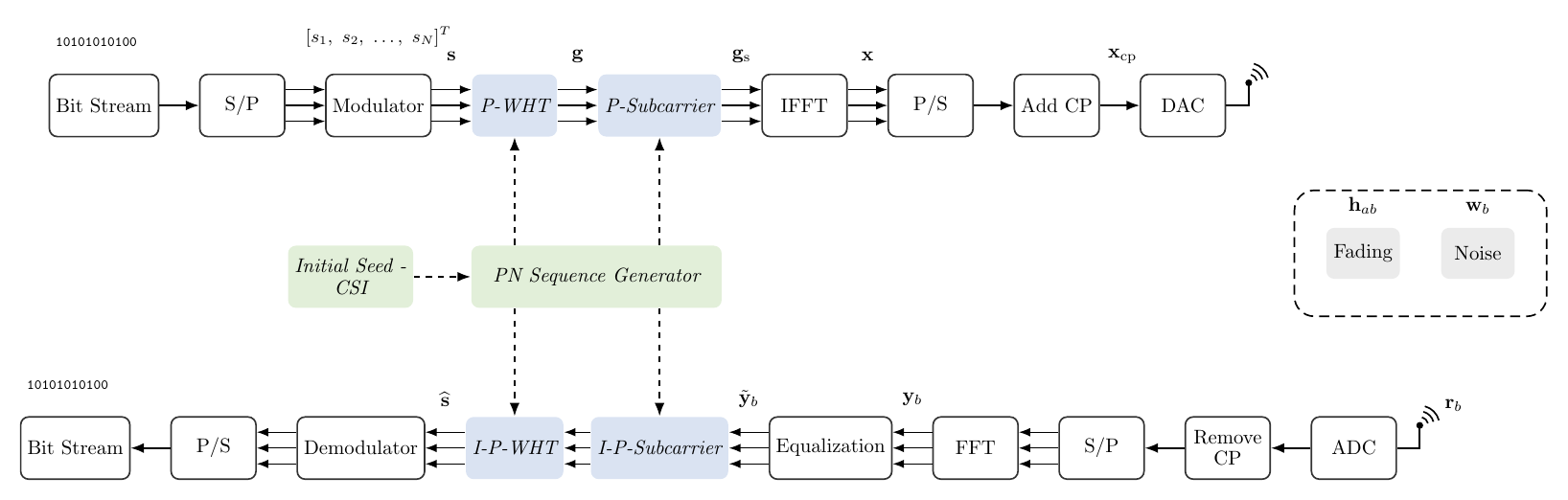}\\
  \caption{{End-to-end transceiver architecture of the proposed P-WHT and subcarrier index permutation based PLS-enhanced SISO-OFDM system.}}
  \label{Fig:2 Model}  \end{center}
\end{figure*}

\section{PROPOSED LOW COMPLEXITY PLS MODEL}
\label{sec:PLS_scheme}

This section presents a low-complexity PLS enhancement for SISO-OFDM that combines CSI-derived session seeds with seed-controlled pre-IFFT transformations to improve reliability and hinder passive eavesdropping. The transceiver in Fig.~\ref{Fig:2 Model} comprises five stages: CSI-based seed extraction, PN-sequence generation, transmitter processing, channel propagation, and receiver processing.

\subsection{CSI-BASED SEED EXTRACTION}
\label{ssec:CSI_seed}

\begin{figure}[!t]
  \centering
  \vspace*{-15pt} %
  \hspace*{-15pt} 
  \includegraphics[width=3.7in, height=6in]{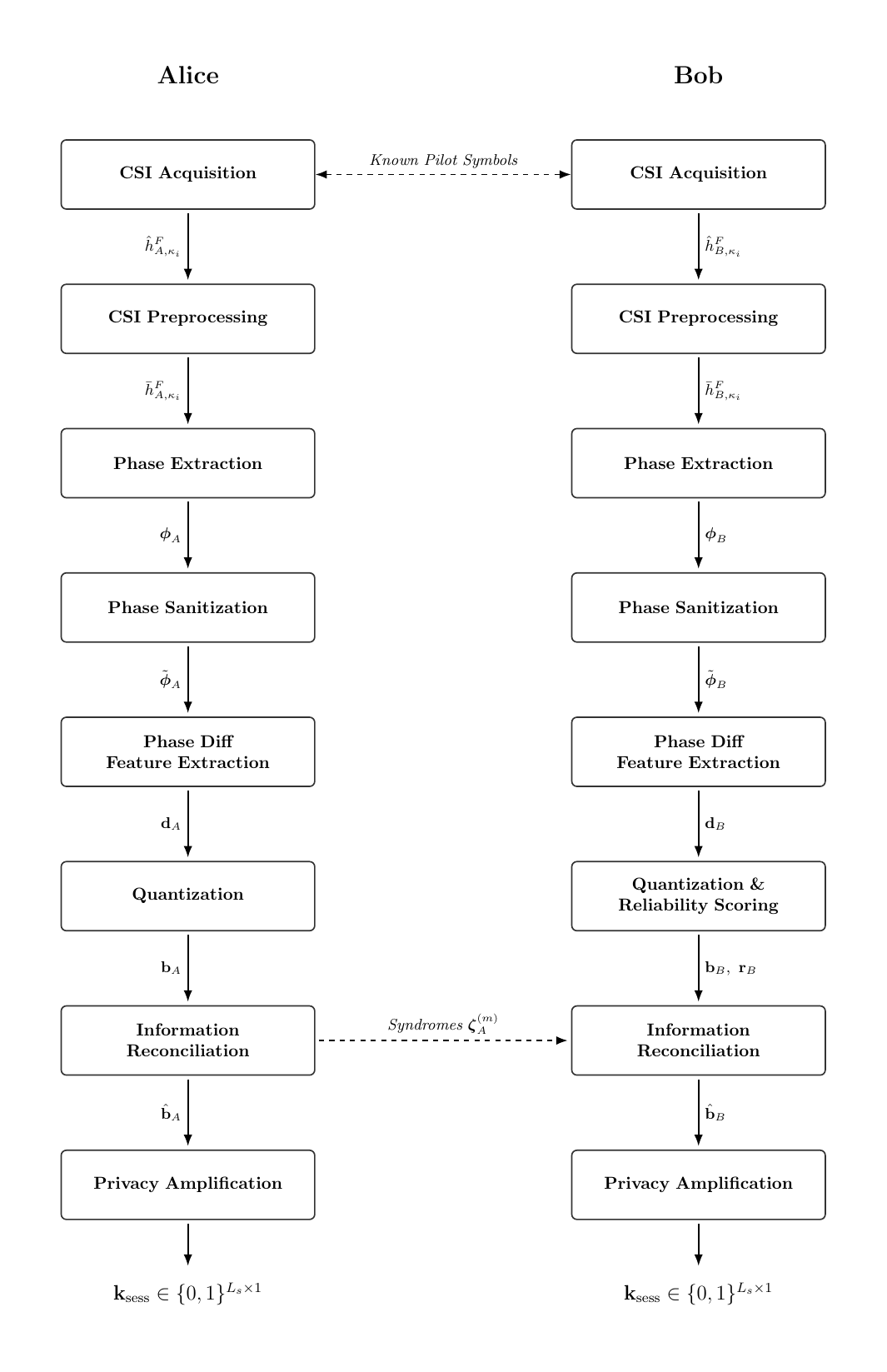}
  \vspace*{-10pt} %
  \caption{Proposed reciprocal CSI-based session seed generation procedure.}
  \label{Fig-Seed_PLS}
  \vspace*{-10pt} %
\end{figure}

In practical TDD systems, Alice and Bob generally do not acquire identical CSI because of receiver noise, hardware impairments, non simultaneous channel probing, and channel estimation errors. Consequently, a robust seed generation is required, since a single seed-bit mismatch desynchronizes the legitimate users. To address this issue, a lightweight CSI based seed extraction stage is proposed as shown in Fig.~\ref{Fig-Seed_PLS}.

\subsubsection{CSI acquisition}
To extract reciprocal channel randomness, Alice and Bob probe selected OFDM subcarriers using pilot symbols. Let $\mathcal{S}_{p}=\{\kappa_1,\kappa_2,\dots,\kappa_{N_p}\}$ denote the ordered set of probed subcarrier indices, where $N_p$ is the number of probed subcarriers. For each
$i=1,2,\dots,N_p$, the corresponding frequency domain CSI observations are modeled as
$
\hat{h}_{A,\kappa_i}^{F}=h_{\kappa_i}^{F}+v_{A,\kappa_i}^{F}
$
and
$
\hat{h}_{B,\kappa_i}^{F}=h_{\kappa_i}^{F}+v_{B,\kappa_i}^{F},
$
where $h_{\kappa_i}^{F}$ denotes the common reciprocal channel coefficient on the
$\kappa_i$th probed subcarrier, while $v_{A,\kappa_i}^{F}$ and $v_{B,\kappa_i}^{F}$ denote the effective frequency domain CSI estimation errors at Alice and Bob, respectively, including
receiver noise, hardware non-reciprocity, and channel estimation errors.
{\subsubsection{CSI preprocessing}
\label{sssec:local_csi_smoothing}

Although the probed channel is reciprocal, the CSI estimates of Alice and Bob differ, since their estimation errors are independent. To suppress these errors before phase extraction, each user applies a centered moving sum across adjacent probed subcarriers, following the frequency-domain averaging principle in \cite{Moving_Avg6157662}:
\begin{equation}
\bar{h}^{F}_{u,\kappa_i}
=
\sum_{\ell=\max(1,i-w_{\mathrm{s}})}
     ^{\min(N_p,i+w_{\mathrm{s}})}
\hat{h}^{F}_{u,\kappa_\ell},
\qquad i=1,\ldots,N_p.
\label{eq:local_csi_smoothing}
\end{equation}
Here, $u\in\{A,B\}$ and $W=2w_{\mathrm{s}}+1$ is the common window length with a nonnegative integer $w_{\mathrm{s}}$. Setting $w_{\mathrm{s}}=0$ ($W=1$) leaves the CSI observations unchanged.
}

\subsubsection {Phase extraction}
Motivated by \cite{Phase_Yuan2024_MultisubcarrierPhaseDifference}, the proposed scheme extracts CSI phase samples over multiple probed OFDM subcarriers and adapts them for session seed generation in the proposed PLS framework.  This multisubcarrier phase representation preserves richer channel dependent information than scalar CSI statistics, such as the average channel gain or total received channel power. For each user $u\in\{A,B\}$, the phase vector is extracted
from the preprocessed CSI as 
\begin{equation}
\boldsymbol{\theta}_{u}
=
\left[
\angle\!\left(\bar{h}_{u,\kappa_1}^{F}\right),
\angle\!\left(\bar{h}_{u,\kappa_2}^{F}\right),
\dots,
\angle\!\left(\bar{h}_{u,\kappa_{N_p}}^{F}\right)
\right]^{T}.
\label{eq:principal_phase_vec}
\end{equation}
The unwrapped phase vector suitable for subsequent processing stages is then obtained as follows:
\begin{equation}
\boldsymbol{\phi}_{u}
=
\operatorname{unwrap}\!\left(\boldsymbol{\theta}_{u}\right)
=
\left[
\phi_{u,1},\phi_{u,2},\dots,\phi_{u,N_p}
\right]^{T}
\in\mathbb{R}^{N_p\times 1}.
\label{eq:phase_vec}
\end{equation}

\subsubsection {Phase sanitization}
After phase unwrapping, the extracted CSI phase samples may still exhibit residual linear
distortion arising from synchronization offsets and hardware impairments. Following the
linear phase sanitization principle adopted in \cite{CSI_Phase_7460092}, the proposed scheme
compensates this distortion prior to phase difference extraction. The distortion parameters are estimated by least squares (LS) regression over all
probed subcarriers, thereby improving robustness under noisy CSI phase observations. Let
$\bar{\kappa}=\frac{1}{N_p}\sum_{i=1}^{N_p}\kappa_i$ denote the mean probed subcarrier index and
$\mu_{\phi,u}=\frac{1}{N_p}\sum_{i=1}^{N_p}\phi_{u,i}$ denote the mean phase. The
corresponding slope $a_u$ and intercept $b_u$ are obtained as follows:
\begin{subequations}\label{eq:phase_detrend_scalars}
\begin{align}
a_u &=
\frac{\sum_{i=1}^{N_p}(\kappa_i-\bar{\kappa})(\phi_{u,i}-\mu_{\phi,u})}
{\sum_{i=1}^{N_p}(\kappa_i-\bar{\kappa})^2},
\label{eq:phase_detrend_scalars_a}\\
b_u &= \mu_{\phi,u}-a_u\bar{\kappa}.
\label{eq:phase_detrend_scalars_b}
\end{align}
\end{subequations}
The corrected phase vector $\tilde{\boldsymbol{\phi}}_{u}$ is then formed with following entries:
\begin{equation}
\tilde{\phi}_{u,i}=\phi_{u,i}-(a_u \kappa_i+b_u),
\qquad i=1,2,\dots,N_p.
\label{eq:corrected_phase_entry}
\end{equation}
This operation removes only the dominant linear impairment component; nonlinear phase mismatch is not assumed to be corrected and is instead handled by subsequent stages.

\subsubsection {Sparse phase difference feature extraction}
The corrected phase samples
\(\{\tilde{\phi}_{u,i}\}_{i=1}^{N_p}\) are  used to construct pairwise
phase difference features. Since using all $\binom{N_p}{2}$ pairs would increase computational cost and introduce redundant features, a sparse subset of pairs is selected. Therefore, for a prescribed within-pair offset $\Delta$ and inter-pair stride
$J$, we define
\begin{equation}
\begin{aligned}
i_r &= 1+(r-1)J,\\
j_r &= i_r+\Delta,\qquad r=1,2,\dots,N_d,
\end{aligned}
\label{eq:sparse_pair_rule}
\end{equation}
where $N_d$ denotes the number of selected phase difference pairs and is calculated as follows:
\begin{equation}
N_d=\left\lfloor \frac{N_p-\Delta-1}{J}\right\rfloor +1.
\label{eq:number_of_pairs}
\end{equation}
The resulting sparse pair set is given by
\[
\mathcal{P}_{d}
=
\left\{
(i_r,j_r)
\right\}_{r=1}^{N_d},
\qquad
1\leq i_r<j_r\leq N_p.
\]
This deterministic construction allows Alice and Bob to generate the same pair set locally.
The parameters $\Delta$ and $J$ control the pair separation and the overlap among
successive features, respectively. The corresponding phase difference feature vector is
defined as
\begin{equation}
\mathbf{d}_{u}
=
\left[
d_{u,1},d_{u,2},\dots,d_{u,N_d}
\right]^{T}
\in\mathbb{R}^{N_d\times 1},
\label{eq:phase_diff_vec}
\end{equation}
where \(d_{u,r}={\tilde{\phi}_{u,i_r}-\tilde{\phi}_{u,j_r}}\), for \(r=1,2,\dots,N_d\).
Hence, each entry of $\mathbf{d}_{u}$ represents the phase difference associated
with one selected pair of interleaved probed subcarriers. Since the CSI of adjacent subcarriers is  correlated,  the $N_d$ features are interleaved by a fixed public permutation $\boldsymbol{\pi}=[\pi_1,\ldots,\pi_{N_d}]^T$, known to Alice and Bob.

{ 

\subsubsection {Quantization}
{The interleaved features are converted into binary values by a group-wise median-threshold quantizer. The feature index set is partitioned into $G$ deterministic groups, and each feature is compared with the median of its own group. This quantizer is the one-bit case of the Block-Gray quantization in~\cite{Phase_Yuan2024_MultisubcarrierPhaseDifference}, applied within each group, and it uses the median as the threshold, as in~\cite{Quantization_8638248}, because of its robustness against outliers.}
Let
\[
Q=\left\lceil \frac{N_d}{G}\right\rceil
\]
denote the nominal group size. For \(g=1,2,\dots,G\), the $g$th group is defined as
\begin{equation}
\mathcal{G}_{g}
=
\left\{
(g-1)Q+1,\,(g-1)Q+2,\dots,\min(gQ,N_d)
\right\}.
\label{eq:deterministic_grouping}
\end{equation}
For each group $g$ and user $u\in\{A,B\}$, the local median is $\tilde{\mu}_{u,g}=\operatorname{median}\{d_{u,r}:r\in\mathcal{G}_{g}\}$, where, for an even group size $|\mathcal{G}_{g}|$, the median is the mean of the two middle values.
{The quantized output for $r\in\mathcal{G}_{g}$ is
\begin{equation}
\tilde{b}_{u,r}
=
\begin{cases}
1, & d_{u,r}>{\tilde\mu_{u,g}},\\[2pt]
0, & \text{otherwise}.
\end{cases}
\label{eq:mean_quantizer}
\end{equation}
Each feature yields one bit; no guard zone or index exchange is used.
The provisional binary sequences are\begin{equation}
\begin{aligned}
\mathbf{b}_{A}
&= [\tilde{b}_{A,1},\ldots,\tilde{b}_{A,N_d}]^{T}
\in\{0,1\}^{N_d\times1},\\
\mathbf{b}_{B}
&= [\tilde{b}_{B,1},\ldots,\tilde{b}_{B,N_d}]^{T}
\in\{0,1\}^{N_d\times1}.
\end{aligned}
\label{eq:provisional_bit_vectors}
\end{equation}
For reconciliation, Bob assigns each feature $r\in\mathcal{G}_g$
the local reliability score
\begin{equation}
r_{B,r}=|d_{B,r}-\tilde{\mu}_{B,g}|\min\!\left(m_{B,i_r},m_{B,j_r}\right),
\label{eq:local_reliability}
\end{equation}
where
$m_{B,i}=\max(x_{B,i},y_{B,i})+\tfrac12\min(x_{B,i},y_{B,i})$
approximates the magnitude $|\bar{h}_{B,\kappa_i}^{F}|$ of
Bob's preprocessed CSI. Here,
$x_{B,i}=|\Re\{\bar{h}_{B,\kappa_i}^{F}\}|$ and
$y_{B,i}=|\Im\{\bar{h}_{B,\kappa_i}^{F}\}|$,
for $i=1,\ldots,N_p$.
The score combines the distance from the group threshold with
the smaller magnitude estimate of the two subcarriers forming
feature $r$. Lower scores indicate lower assigned reliability.
The scores and the positions selected for Chase decoding
remain local to Bob.

}

}

\noindent\textit{Remark:}
To increase the feature pool without increasing the probing overhead
$N_p$, the sparse rule in \eqref{eq:sparse_pair_rule} can be extended
to multiple offsets, e.g., $\Delta\in\{\Delta_1,\Delta_2,\ldots\}$.
The resulting phase difference features are then aggregated prior to quantization, increasing the number of candidate features while preserving the same probed subcarriers.

\subsubsection{Information reconciliation (IR)}

{

To correct mismatches between $\mathbf{b}_{A}$ and
$\mathbf{b}_{B}$, a binary Bose-Chaudhuri-Hocquenghem
(BCH) code is employed using the syndrome-based secure sketch
construction in \cite{BCH_dodis2008fuzzy}.
Let $(n_c,k_c,t_c)$ denote the code length, dimension,
and hard-decoding correction capability, respectively.

The provisional sequences are divided into $M_c=\lfloor N_d/n_c\rfloor$ blocks.  Here, $\mathbf{c}_{u}^{(m)}\in\{0,1\}^{n_c\times1}$
denotes the $m$th block of $\mathbf{b}_{u}$, for
$u\in\{A,B\}$ and $m=1,\ldots,M_c$. A fixed public block interleaver forms $\mathbf{c}_{u}^{(m)}$ from positions
$m, m+M_c,\ldots,m+(n_c-1)M_c$ of $\mathbf{b}_{u}$, so that adjacent features
fall into different blocks; the remaining $N_d-n_cM_c$ features are not used.

Let $\mathbf{H}_{c}\in\{0,1\}^{(n_c-k_c)\times n_c}$
denote the parity-check matrix. Alice sends the syndrome
\begin{equation}
\boldsymbol{\zeta}_{A}^{(m)}
=\mathbf{H}_{c}\mathbf{c}_{A}^{(m)}\pmod 2
\in\{0,1\}^{(n_c-k_c)\times1}.
\label{eq:bch_syndrome_alice}
\end{equation}
Using his corresponding block, Bob obtains the error syndrome
\begin{equation}
\boldsymbol{\zeta}_{e}^{(m)}
=
\boldsymbol{\zeta}_{A}^{(m)}\oplus
\bigl(\mathbf{H}_{c}\mathbf{c}_{B}^{(m)}\bmod 2\bigr).
\label{eq:bch_error_syndrome}
\end{equation}
Here, $\oplus$ denotes bitwise exclusive OR (XOR).

Bob uses Chase-style decoding
\cite{Chase_1054746,Fast_Chase_10087264}.
For each block, he selects the $p$  positions
with the smallest scores in \eqref{eq:local_reliability}
and tests all $2^p$ flip patterns.
Here, $p$ is a nonnegative integer with $p\leq n_c$ .
Each trial starts from $\mathbf{c}_{B}^{(m)}$:
Bob flips the indicated bits and recomputes the error syndrome.
If hard BCH decoding succeeds, he applies the returned
correction to the trial block.

Bob retains reconstructed blocks whose syndrome equals
$\boldsymbol{\zeta}_{A}^{(m)}$. He selects
$\hat{\mathbf{c}}_{B}^{(m)}$ with the smallest sum of scores
over positions where it differs from $\mathbf{c}_{B}^{(m)}$.
Score ties use increasing bit index; equal costs use
a fixed trial order. If no candidate remains, decoding fails.
Setting $p=0$ recovers hard BCH decoding.
A matching syndrome alone does not guarantee recovery
of Alice's block.

Alice and Bob concatenate $\mathbf{c}_{A}^{(m)}$ and the selected blocks
$\hat{\mathbf{c}}_{B}^{(m)}$, respectively, for $m=1,\ldots,M_c$,
to obtain $\hat{\mathbf{b}}_{A}$ and $\hat{\mathbf{b}}_{B}$.
Here, $\hat{\mathbf{b}}_{A},\hat{\mathbf{b}}_{B}
\in\{0,1\}^{N_b\times1}$, with $N_b=n_cM_c$.
When reconciliation is correct, these sequences are identical
and form the input to the subsequent PA stage.
The public syndromes contain $(n_c-k_c)M_c$ bits.

}

\subsubsection {PA and final seed generation}
Under successful reconciliation, the reconciled binary vectors at Alice and Bob are identical.
Accordingly, the common reconciled vector is defined as
\(\hat{\mathbf{b}}=\hat{\mathbf{b}}_{A}=\hat{\mathbf{b}}_{B}\).
PA is then applied to \(\hat{\mathbf{b}}\) to reduce residual bias and
mitigate the information leakage introduced by public reconciliation. In this work,
SHAKE256 \cite{SHAKE256_PQC_Blockchain_IoT_2025_10756206} is employed to derive
an \(L_s\)-bit session seed as
\begin{equation}
\mathbf{k}_{\mathrm{sess}}
=
\operatorname{SHAKE256}
\left(
\hat{\mathbf{b}}\,\|\,n_{\mathrm{blk}},\,L_s
\right)
\in\{0,1\}^{L_s\times 1},
\label{eq:privacy_amplified_seed_shake256}
\end{equation}
where \(n_{\mathrm{blk}}\) denotes the coherence block index used to prevent seed reuse
across different coherence blocks, and \(L_s\) specifies the desired seed length. This hash-based seed derivation does not by itself establish a post-leakage entropy or cryptographic security level.

\subsection{PN-SEQUENCE GENERATOR}
\label{ssec:PN}

To generate the permutation sequences required by the proposed OFDM security
operations, the session seed \(\mathbf{k}_{\mathrm{sess}}\) is provided as the input to
an extendable-output function (XOF). Specifically, ASCON-XOF is employed to
expand \(\mathbf{k}_{\mathrm{sess}}\) into pseudorandom streams due to its lightweight
construction and suitability for resource constrained devices, in line with the National Institute of Standards and Technology (NIST)
lightweight cryptography standardization effort~\cite{ASCON_Hash_Windarta_IEEEAccess_2022}.

{The proposed scheme uses three permutation sequences: WHT row and
column permutations and subcarrier index permutation before the IFFT.
Distinct operation identifiers separate their ASCON-XOF inputs. These
three streams preserve the stage-wise implementation; only two effective
permutations determine the transmitted waveform, as shown in
Section~\ref{sec:Perf}-\ref{ssec:keyspace_security}. For \({\tau}\in\{r,c,s\}\), the input is constructed as
}
\begin{equation}
    \mathbf{m}_{{\tau}}
    =
    \mathbf{k}_{\mathrm{sess}}
    \parallel
    \operatorname{enc}(N)
    \parallel
    \operatorname{enc}(\lambda_{{\tau}}),
    \label{eq:ascon_input_pn}
\end{equation}
where \(\operatorname{enc}(N)\) and \(\operatorname{enc}(\lambda_{\tau})\) are the fixed length binary vectors that represent the number of OFDM subcarriers \(N\) and the operation identifier \(\lambda_{\tau}\), respectively.

The ASCON-XOF output streams are converted into permutation sequences using a
rejection-sampled Fisher-Yates (FY) shuffling procedure~\cite{FisherYates_Krausz_2023_FixedWeightSampling,FisherYates_TVLSI_2025_10988891}.
An XOF word denotes \(w\) consecutive output bits interpreted as an unsigned integer.
To avoid modulo-induced bias, only XOF words in the accepted interval
\(\{0,1,\ldots,T-1\}\) are used, where \(T\) is chosen to be divisible by the current
FY range. Hence, at the \(i\)-th shuffle step, each index in
{\(\{1,2,\ldots,i\}\)} is selected with equal probability, producing an unbiased
permutation over \(\mathcal{S}_{N}\), where \(\mathcal{S}_{N}\) denotes the set of all
permutations of  {\(\{1,2,\ldots,N\}\)}.

Accordingly, the PN-control output is defined as
\begin{equation}
    \mathbf{p}_{\mathrm{seq}}
    =
    \left\{
    \mathbf{p}_{\mathrm{seq}}^{(r)},
    \mathbf{p}_{\mathrm{seq}}^{(c)},
    \mathbf{p}_{\mathrm{seq}}^{(s)}
    \right\},
    \label{eq:pn_seq_set}
\end{equation}
where \(\mathbf{p}_{\mathrm{seq}}^{({\tau})}\in\mathcal{S}_{N}\) for \({\tau}\in\{r,c,s\}\).
The sequences \(\mathbf{p}_{\mathrm{seq}}^{(r)}\) and
\(\mathbf{p}_{\mathrm{seq}}^{(c)}\) control the row and column permutations of the WHT
matrix, respectively, while \(\mathbf{p}_{\mathrm{seq}}^{(s)}\) controls the
subcarrier index permutation before the IFFT operation.

\begin{algorithm}[t]
  \caption{PN-Sequence Generation}
  \label{alg:PNseq_FY}
  \footnotesize
  \begin{algorithmic}[1]
    \Require
      Session seed \(\mathbf{k}_{\mathrm{sess}}\in\{0,1\}^{L_s\times 1}\),
      subcarriers \(N\), word length \(w\geq \lceil\log_2 N\rceil\)
    \Ensure
      PN-control permutation set
      \(\mathbf{p}_{\mathrm{seq}}
      =
      \{\mathbf{p}_{\mathrm{seq}}^{(r)},
      \mathbf{p}_{\mathrm{seq}}^{(c)},
      \mathbf{p}_{\mathrm{seq}}^{(s)}\}\)

    \State Assign identifiers/ tags:
    \(\lambda_r\gets1\), \(\lambda_c\gets2\), \(\lambda_s\gets3\)

    \For{\({\tau}\in\{r,c,s\}\)}
        \State Construct the ASCON-XOF input
        \[
        \mathbf{m}_{\tau}
        \gets
        \mathbf{k}_{\mathrm{sess}}
        \parallel
        \operatorname{enc}(N)
        \parallel
        \operatorname{enc}(\lambda_{\tau}).
        \]

        \State Generate the XOF stream:
        \[
        \mathcal{Z}_{\tau}
        \gets
        \operatorname{ASCON\text{-}XOF}(\mathbf{m}_{\tau}).
        \]

        \State Initialize
     \[
        \mathbf{p}_{\mathrm{seq}}^{({\tau})}
        \gets
        {[1,2,\ldots,N]^T}.
        \]

        \For{{\(i=N,N-1,\ldots,2\)}}
            \State Set {\(m\gets i\)} and
            \(T\gets \left\lfloor 2^w/m \right\rfloor m\)

            \Repeat
                \State Draw \(R\gets\operatorname{NextWord}(\mathcal{Z}_{\tau},w)\)
            \Until{\(R<T\)}

            \State Compute {\(j\gets (R\bmod m)+1\)}

            \State Swap \(p_{\mathrm{seq},i}^{({\tau})}\) and
            \(p_{\mathrm{seq},j}^{({\tau})}\)
        \EndFor
    \EndFor

    \State \Return
    \(\mathbf{p}_{\mathrm{seq}}
    =
    \{\mathbf{p}_{\mathrm{seq}}^{(r)},
    \mathbf{p}_{\mathrm{seq}}^{(c)},
    \mathbf{p}_{\mathrm{seq}}^{(s)}\}\)
  \end{algorithmic}
\end{algorithm}

Using Algorithm~\ref{alg:PNseq_FY}, the three permutation sequences are generated as
\begin{align}
    \mathbf{p}_{\mathrm{seq}}^{(r)}
    &=
    \operatorname{FY}(\mathcal{Z}_{r},N), \\
    \mathbf{p}_{\mathrm{seq}}^{(c)}
    &=
    \operatorname{FY}(\mathcal{Z}_{c},N), \\
    \mathbf{p}_{\mathrm{seq}}^{(s)}
    &=
    \operatorname{FY}(\mathcal{Z}_{s},N),
\end{align}
where \(\operatorname{FY}(\cdot)\) denotes the rejection-sampled FY mapping
defined in Algorithm~\ref{alg:PNseq_FY}.

The row and column permutation sequences,
\(\mathbf{p}_{\mathrm{seq}}^{(r)}\) and \(\mathbf{p}_{\mathrm{seq}}^{(c)}\), are
converted into the corresponding permutation matrices \(\mathbf{P}_{r}\) and
\(\mathbf{P}_{c}\), respectively. Similarly, the subcarrier index permutation
sequence \(\mathbf{p}_{\mathrm{seq}}^{(s)}\) is converted into the permutation matrix
\(\mathbf{P}_{s}\), which is used to reorder the frequency domain subcarrier indices
before the IFFT operation.

\noindent
\textit{Remark:}
The rejection step in Algorithm~\ref{alg:PNseq_FY} is included only to eliminate
modulo-induced bias in the FY index generation. Rejected XOF words are
discarded and replaced by newly drawn words from the ASCON-XOF stream. By choosing
\(w\) larger than \(\lceil\log_2 N\rceil\), e.g., \(w=16\) or \(w=32\), the rejection
probability becomes small, and the PN generator retains linear expected complexity
with no additional complex multiplications (CMs).

\subsection{TRANSMITTER PROCESSING}
\label{ssec:TxP}

The transmitter block is responsible for transforming the input bitstream into a secure time domain OFDM signal. The transmission chain integrates conventional OFDM modulation with lightweight PLS enhancements. Specifically, the following operations are performed: binary-to-symbol mapping,   P-WHT spreading, subcarrier index permutation in the frequency domain, and conversion to the time domain using the IFFT, followed by CP insertion. These operations preserve the nominal OFDM numerology and are evaluated through Bob's reliability and Eve's detection performance under the specified receiver models.

The transmitter processes a binary input sequence of length $\mathcal{K}$ bits. This bitstream is divided into $N$ groups, each containing $\log_2 M$ bits. Each group is then mapped to a corresponding complex symbol from the $M$-QAM constellation using Gray coding. The resulting frequency domain symbol vector is denoted as $ \mathbf{{s}} = \left[ {s_1,\; s_2,\; \ldots,\; s_N} \right]^T \in \mathbb{C}^{N \times 1}.
$

To introduce symbol level randomness and lightweight spreading, the vector $\mathbf{s}$ is next processed via P-WHT. The conventional WHT is a real-valued, orthogonal matrix-based transformation that enables fast and energy preserving signal spreading. Its unique matrix structure with $\pm 1$ elements and recursive butterfly-based implementation make it particularly attractive for low complexity systems. $\mathbf{W} \in \mathbb{R}^{N \times N}$ denotes the standard Hadamard matrix of order $N$. To construct the permuted spreading matrix, the normalized Hadamard matrix
$\hat{\mathbf{W}}=\frac{1}{\sqrt{N}}\mathbf{W}$ is permuted using the row and
column permutation matrices $\mathbf{P}_{r},\mathbf{P}_{c}\in\{0,1\}^{N\times N}$,
which are derived from the permutation sequences
$\mathbf{p}_{\mathrm{seq}}^{(r)}$ and $\mathbf{p}_{\mathrm{seq}}^{(c)}$,
respectively, introduced in Section~{\ref{sec:PLS_scheme}-}\ref{ssec:PN}. These matrices reorder the
rows and columns of $\hat{\mathbf{W}}$, thereby generating the P-WHT
spreading structure.

The permuted spreading matrix  can then be written as
\begin{equation}
{\mathbf{W}_{\mathrm{p}}}
=
\mathbf{P}_{r}\hat{\mathbf{W}}\mathbf{P}_{c}
\in \mathbb{R}^{N \times N}.
\label{eq:cwht_matrix}
\end{equation}
As the permutation matrices satisfy $\mathbf{P}_r^H = \mathbf{P}_r^{-1}$ and $\mathbf{P}_c^H = \mathbf{P}_c^{-1}$, and the normalized Hadamard matrix obeys $\hat{\mathbf{W}}^H \hat{\mathbf{W}} = \bm{I}_N$, consequently we have ${\mathbf{W}_{\mathrm{p}}}{}^{H}{\mathbf{W}_{\mathrm{p}}}
=
\mathbf{P}_{c}^{H}\hat{\mathbf{W}}^{H}\mathbf{P}_{r}^{H}\mathbf{P}_{r}\hat{\mathbf{W}}\mathbf{P}_{c}
=
\mathbf{P}_{c}^{H}\hat{\mathbf{W}}^{H}\hat{\mathbf{W}}\mathbf{P}_{c}
=
\mathbf{P}_{c}^{H}\bm{I}_N\mathbf{P}_{c}
=
\bm{I}_N.$
hence, ${\mathbf{W}_{\mathrm{p}}}$ is unitary and therefore orthogonal. The transformed signal vector is then computed as
\begin{equation}
\mathbf{g}
=
{\mathbf{W}_{\mathrm{p}}}\mathbf{s}
\in \mathbb{C}^{N \times 1}.
\label{eq:cwht_spreading}
\end{equation}

Owing to the orthogonality of ${\mathbf{W}_{\mathrm{p}}}$, the transformation preserves the signal energy, i.e., $\|\mathbf{g}\|^2 = \|\mathbf{s}\|^2$, ensuring that the spreading operation does not distort the transmitted signal. Additionally, since ${\mathbf{W}_{\mathrm{p}}}$ has real coefficients,  it introduces symbol level confusion for potential eavesdroppers while avoiding complex valued multiplications. This makes the scheme particularly well suited for resource constrained devices.

Subcarrier index permutation is then applied to the precoded signal $\mathbf{g}$ in the frequency domain. This permutation reorders the spread components according to the session seed.  The subcarrier index permutation matrix $\mathbf{P}_s\in\{0,1\}^{N\times N}$ is derived from the permutation sequence  $\mathbf{p}_{\mathrm{seq}}^{(s)}$ . {Defining
$\mathbf{P}_{\mathrm{eff}}=\mathbf{P}_{s}\mathbf{P}_{r}$, the resulting
signal can be written equivalently as
\begin{equation}
\mathbf{g}_{\mathrm{s}}
=
\mathbf{P}_{s}\mathbf{g}
=
\mathbf{P}_{s}\mathbf{P}_{r}\hat{\mathbf{W}}\mathbf{P}_{c}\mathbf{s}
=
\mathbf{P}_{\mathrm{eff}}\hat{\mathbf{W}}\mathbf{P}_{c}\mathbf{s}.
\label{eq:effective_waveform_permutation}
\end{equation}}
{The product $\mathbf{P}_{\mathrm{eff}}$ is a permutation matrix, so this regrouping leaves the transmitted waveform and Bob's inverse processing unchanged.}

This operation randomizes the association between the P-WHT transformed symbols and the OFDM subcarrier indices, thereby obscuring the fixed subcarrier-symbol mapping with negligible arithmetic overhead. The matrix $\mathbf{P}_{s}$ provides seed controlled index-domain permutation thus preventing the transformed components from occupying publicly predictable subcarrier positions. While this permutation is SNR-neutral in uncoded OFDM, it can also act as a frequency interleaver in coded OFDM by dispersing coded bits over different faded subcarriers. This interpretation is consistent with coded OFDM interleaving studies, where interleaving is used to randomize burst errors and improve the effectiveness of channel decoding~\cite{Adaptive_Interleaving_OFDM_1002494}. Therefore, in the proposed scheme, subcarrier index permutation mainly serves as a lightweight obfuscation mechanism, with additional interleaving relevance when channel coding is employed. The resulting transmitter-side waveform transformation is summarized in Algorithm~\ref{alg:ChaoticWHT}.

The resulting permuted symbol vector $\mathbf{g}_{\mathrm{s}}$ is subsequently processed through the IFFT block, denoted by $\mathbf{F}^H \in \mathbb{C}^{N \times N}$, where $\mathbf{F}$ represents the DFT matrix. This transformation maps the frequency domain data symbols onto orthogonal subcarriers, yielding the corresponding time domain OFDM signal suitable for transmission. The complete transformation from the QAM-modulated symbol vector $\mathbf{s}$ to the time domain output $\mathbf{x}$ is thus expressed as follows:
\[
\mathbf{x} = \mathbf{F}^H \mathbf{g}_{\mathrm{s}} \in \mathbb{C}^{N \times 1},
\]
\begin{equation}
\mathbf{x}
=
\mathbf{F}^H
\mathbf{P}_{s}
\left(
\mathbf{P}_r
\left(
\frac{1}{\sqrt{N}}\mathbf{W}
\right)
\mathbf{P}_c
\mathbf{s}
\right)
\in \mathbb{C}^{N \times 1}.
\end{equation}

After the IFFT, parallel-to-serial (P/S) conversion is performed, and a CP of length $L_{\mathrm{cp}}$ is prepended to the resulting OFDM symbol to form $\mathbf{x}_{\mathrm{cp}}$, thereby mitigating inter-symbol interference (ISI) caused by multipath propagation. The CP-appended signal is then passed through a digital-to-analog converter (DAC) and transmitted over the wireless channel.

\subsection{CHANNEL PROPAGATION}
\label{ssec:Ch_P}

The transmitted signal $\mathbf{x}_{\mathrm{cp}}$ propagates through a frequency selective channel with $L$ multipath taps. It is received by both the legitimate Rx Bob and passive Eve through their respective channels, $\mathbf{h}_{ab}$ and $\mathbf{h}_{ae} \in \mathbb{C}^{L \times 1}$. Each receiver also superimposes AWGN samples, denoted by $\mathbf{w}_b$ and $\mathbf{w}_e \in \mathbb{C}^{(N + L_{\mathrm{cp}} + L - 1) \times 1}$
 for Bob and Eve, respectively. The corresponding time domain received signals at Bob and Eve are expressed as following:
\begin{align}
\mathbf{r}_b &= \mathbf{h}_{ab} * \mathbf{x}_{\mathrm{cp}} + \mathbf{w}_b, \\
\mathbf{r}_e &= \mathbf{h}_{ae} * \mathbf{x}_{\mathrm{cp}} + \mathbf{w}_e,
\end{align}
where $*$ denotes linear convolution.

\subsection{RECEIVER PROCESSING}
\label{ssec:Rx_P}

Following the analog-to-digital conversion (ADC), removal of the CP and serial-to-parallel (S/P) conversion, the received time domain signals are transformed into the frequency domain using DFT matrix $\mathbf{F} \in \mathbb{C}^{N \times N}$. The frequency domain received vectors at Bob and Eve are given by
\begin{align}
\mathbf{y}_b & = \mathbf{H}_{ab}^{F} \mathbf{F} \mathbf{x} + \tilde{\mathbf{w}}_b, \\
\mathbf{y}_e &= \mathbf{H}_{ae}^{F} \mathbf{F} \mathbf{x} + \tilde{\mathbf{w}}_e,
\end{align}
where $\tilde{\mathbf{w}}_b = \mathbf{F} \mathbf{w}_b$ and $\tilde{\mathbf{w}}_e = \mathbf{F} \mathbf{w}_e$ are the frequency domain noise vectors. Also, $y_{b,k}\triangleq[\mathbf{y}_b]_k$ and $y_{e,k}\triangleq[\mathbf{y}_e]_k$ denote the received values on the $k$th subcarrier, {$k=1,\ldots,N$}. The matrices $\mathbf{H}_{ab}^{F}, \mathbf{H}_{ae}^{F} \in \mathbb{C}^{N \times N}$ are diagonal with elements $\mathbf{h}_{ab}^{F}, \mathbf{h}_{ae}^{F} \in \mathbb{C}^{N \times 1}$ respectively, whose entries satisfy $h_{ab,k}^{F}\sim\mathcal{CN}(0,1)$ and $h_{ae,k}^{F}\sim\mathcal{CN}(0,1)$ for all $k$.

\begin{algorithm}[t]
  \caption{{P-WHT} \& Subcarrier Index Permutation }
  \label{alg:ChaoticWHT}
  \footnotesize
  \begin{algorithmic}[1]
    \Require
      QAM vector \(\mathbf{s}\in\mathbb{C}^{N\times1}\);
      permutation sequences
      \(\mathbf{p}_{\mathrm{seq}}^{(r)}\),
      \(\mathbf{p}_{\mathrm{seq}}^{(c)}\),
      \(\mathbf{p}_{\mathrm{seq}}^{(s)}\) from Algorithm~\ref{alg:PNseq_FY};
      normalized WHT matrix \(\hat{\mathbf{W}}=\frac{1}{\sqrt{N}}\mathbf{W}\)
    \Ensure
      Protected frequency domain vector
      \(\mathbf{g}_{\mathrm{s}}\in\mathbb{C}^{N\times1}\)

 \State Generate permutation matrices:
\[
\begin{aligned}
\mathbf{P}_{r}&\gets\operatorname{permMatrix}\!\left(\mathbf{p}_{\mathrm{seq}}^{(r)}\right),\\
\mathbf{P}_{c}&\gets\operatorname{permMatrix}\!\left(\mathbf{p}_{\mathrm{seq}}^{(c)}\right),\\
\mathbf{P}_{s}&\gets\operatorname{permMatrix}\!\left(\mathbf{p}_{\mathrm{seq}}^{(s)}\right).
\end{aligned}
\]

  \State {Construct the P-WHT matrix:}
    \[
    {\mathbf{W}_{\mathrm{p}}}\gets\mathbf{P}_{r}\hat{\mathbf{W}}\mathbf{P}_{c}.
    \]

    \State {Apply P-WHT spreading:}
    \[
    \mathbf{g}\gets{\mathbf{W}_{\mathrm{p}}}\mathbf{s}.
    \]

\State Apply subcarrier index permutation:
    \[
    \mathbf{g}_{\mathrm{s}}\gets\mathbf{P}_{s}\mathbf{g}.
    \]

    \State \Return \(\mathbf{g}_{\mathrm{s}}\)
  \end{algorithmic}
\end{algorithm}

As each subcarrier undergoes flat fading, frequency domain equalization is performed per subcarrier. The MMSE equalization coefficient for the $k$-th subcarrier is given by \cite{MMSE_aziz2024hybrid}:
\begin{equation}
e_{b,k} = \frac{(h_{ab,k}^{F})^*}{|h_{ab,k}^{F}|^2 + \sigma_b^2}, \qquad {k = 1, \dots, N}.
\label{eq:mmse_coef}
\end{equation}
Then the equalized symbol on subcarrier \(k\) is
\[
\tilde y_{b,k}
\;=\;
e_{b,k}\,y_{b,k}, 
\qquad
y_{b,k}\text{ being the \(k\)-th entry of }\mathbf{y}_b,
\]
equivalently, in vector form we can write 
\begin{equation}
\tilde{\mathbf{y}}_b
=
\underbrace{\bigl[{e_{b,1},\,e_{b,2},\,\dots,\,e_{b,N}}\bigr]^{T}}_{\text{MMSE equalizer }\mathbf{E}_b}\circ  \mathbf{y}_b.
\end{equation}
By avoiding explicit matrix inversion, the per-subcarrier MMSE coefficient minimizes the total mean square error 
$\mathbb{E}\left\{ \left\| \tilde{\mathbf{y}}_b - \mathbf{F} \mathbf{x} \right\|^2 \right\}$, 
while efficiently balancing residual channel distortion and noise enhancement. 
After equalization, Bob reverses {the {transmitter} side waveform transformations}  to recover the $M$-QAM symbols. Specifically, he first applies the inverse subcarrier index permutation using
$\mathbf{P}_{s}^{H}=\mathbf{P}_{s}^{-1}$ and then performs inverse {P-WHT}
de-spreading using ${\mathbf{W}_{\mathrm{p}}}{}^{H}$, yielding
\begin{equation}
\widehat{\mathbf{s}}
=
{\mathbf{W}_{\mathrm{p}}}{}^{H}
\mathbf{P}_{s}^{H}
\tilde{\mathbf{y}}_b.
\label{eq:s_hat_rx}
\end{equation}
Symbol detection is performed for each subcarrier using the nearest neighbor (minimum Euclidean distance) decision rule over the $M$-QAM constellation $\mathcal{S}_M$, given by:

\begin{equation}
\widehat{s}_k
= \arg\min_{a\in\mathcal{S}_M}\left|[\widehat{\mathbf{s}}]_k-a\right|^{2},
\label{eq:ml_qam}
\end{equation}
where $[\widehat{\mathbf{s}}]_k$ denotes the $k$-th entry of $\widehat{\mathbf{s}}$.
The detected symbols are subsequently mapped back to their corresponding binary sequences using the Gray-coding rule employed at the transmitter. Further analytical details are provided in Section~\ref{sec:Analysis}.

\section{THEORETICAL ANALYSIS}
\label{sec:Analysis}

{In this section, the effective SINR expressions for Bob and Eve are first derived. Bob's SINR distribution is then approximated by an IG model fitted to Monte Carlo samples using MATLAB's Distribution Fitter~\cite{Matlab_ref_Ali_dogukan2024reconfigurable}. The suitability of the IG approximation is assessed against representative candidate distributions using quantitative goodness-of-fit and model-selection measures. The MGF of the fitted IG model is subsequently used for numerical BEP evaluation, yielding a semi-analytical BEP analysis.}

\begin{table*}[!t]
\renewcommand{\arraystretch}{1.3}
\caption{Fitted IG parameters for considered SNR values}
\label{tab:IG_params}
\centering
\begin{tabular}{c c c c c c c}
\hline
SNR (dB) & 0 & 5 & 10 & 15 & 20 & 25 \\
\hline
$\mu$ & 
0.7176 & 
1.8367 & 
4.6842 & 
12.3267 & 
34.1657 & 
100.0453 \\
$\lambda$ & 
3.8970 & 
9.5521 & 
19.4747 & 
37.5605 & 
70.6818 & 
143.4561 \\
\hline
\end{tabular}
\end{table*}

\begin{figure*}[!t]
\centering
\subfloat[]{%
  \includegraphics[width=0.48\textwidth]{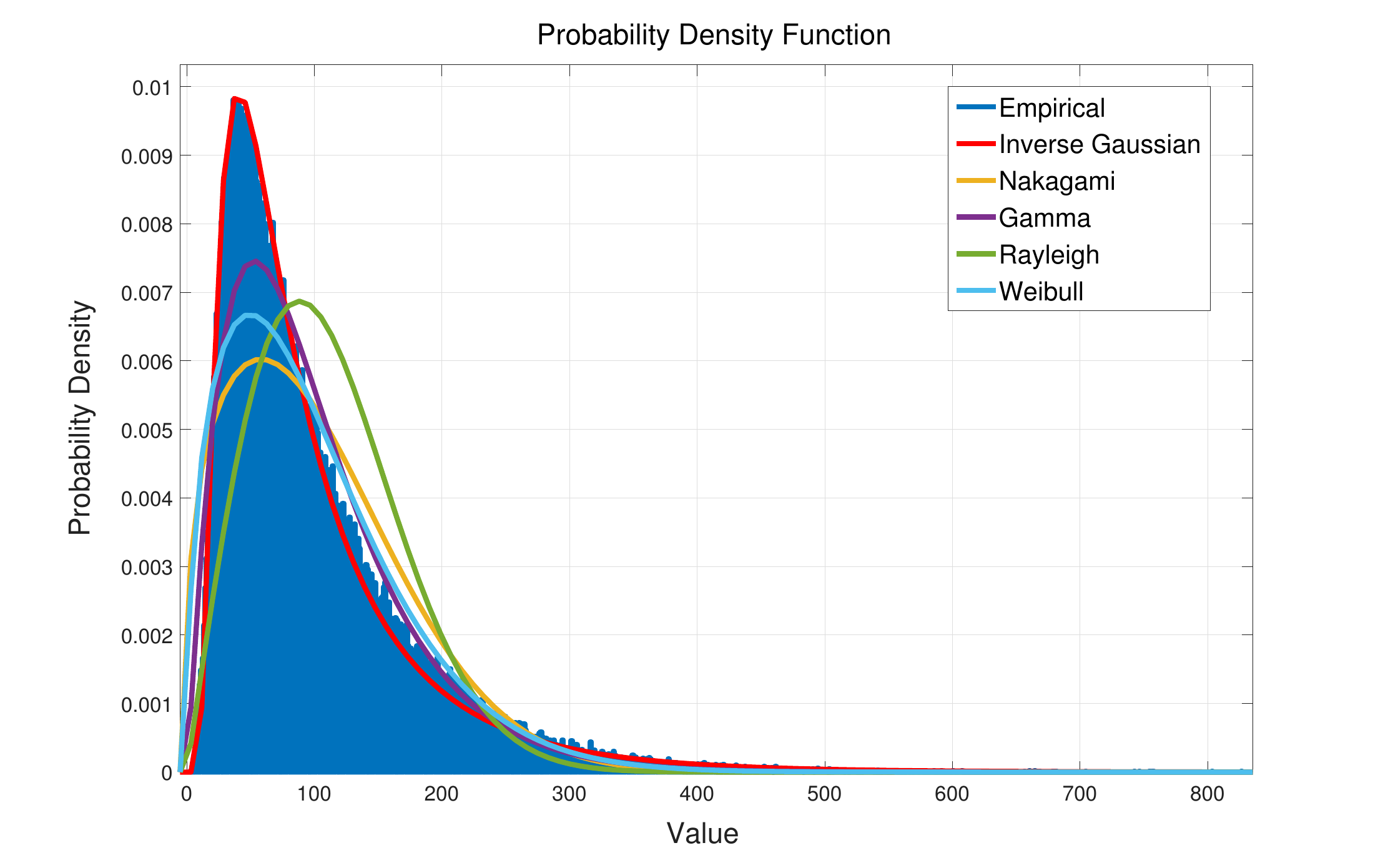}%
  \label{fig:IG_Distribution}
}
\hfill
\subfloat[]{%
  \includegraphics[width=0.48\textwidth]{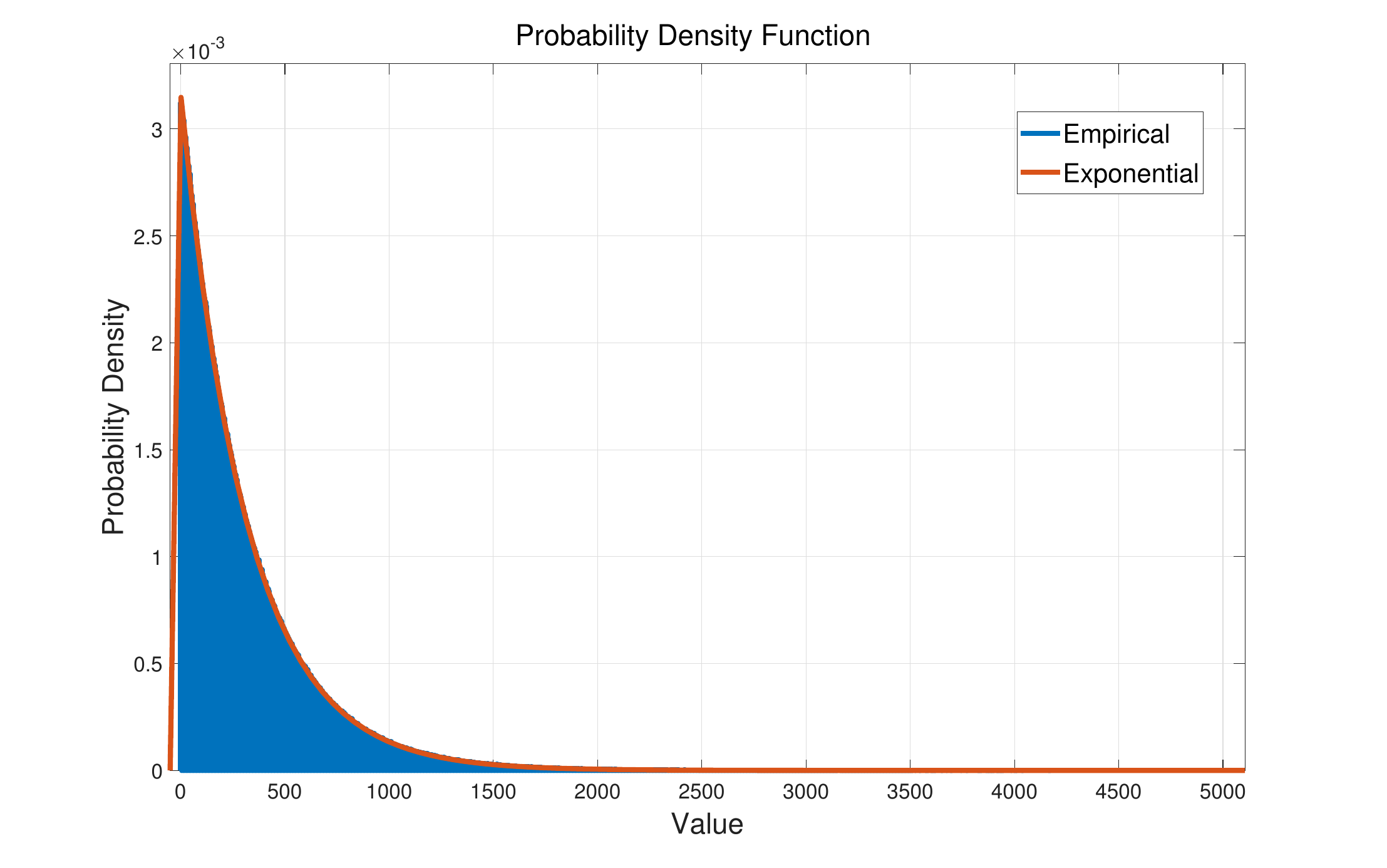}%
  \label{fig:Exp_Distribution}
}
\caption{Post-processing distributions under Rayleigh fading: (a) empirical PDF of the effective SINR for the proposed scheme, overlaid with the fitted IG model, and (b) baseline OFDM with the security features disabled, used as a reference and following an exponential distribution under Rayleigh fading.}
\label{fig:SNR_PDFs}
\end{figure*}

\subsection{STATISTICS OF THE EFFECTIVE SINR AT BOB}
\label{ssec:bob_effective_snr_statistics}

At the legitimate Rx Bob, the effective instantaneous SINR is utilized to evaluate the BEP. The effective instantaneous SINR is obtained at the input of the demodulator based on the recovered symbol vector $\widehat{\mathbf{s}}$ in \eqref{eq:s_hat_rx}, explicitly accounting for the effects of {P-WHT} spreading and  subcarrier index permutation of the precoded signal. The \(k\)-th component of \(\widehat{\mathbf{s}}\) can be decomposed as \cite{SNR_EQ_sandberg2005performance}:
\begin{equation}
\widehat{s}_k \;=\; \alpha\,s_k \;+\; \beta_k \;+\; \delta_k,
\label{eq:soft_decomp}
\end{equation}

where 

\begin{subequations}\label{eq:block_alpha_beta_delta}
\begin{align}
\alpha
&= \frac{1}{N}\sum_{i=1}^{N}\mu_i,
\label{eq:block_alpha_beta_delta_a}\\[2pt]
\mu_i
&= \frac{\bigl|h^{F}_{ab,i}\bigr|^{2}}{\bigl|h^{F}_{ab,i}\bigr|^{2}+\sigma_b^{2}},
\qquad {i=1,\dots,N},
\label{eq:block_alpha_beta_delta_b}\\[2pt]
\beta_k
&=
{\sum_{\substack{i=1\\ i\neq k}}^{N}}
\left(
  {\sum_{j=1}^{N}}
 [{\mathbf{W}_{\mathrm{p}}}]_{j k}\,[{\mathbf{W}_{\mathrm{p}}}]_{j i}\;
  \mu_{j}
\right) s_i ,
\label{eq:block_alpha_beta_delta_c}\\[2pt]
\delta_k
&=
{\sum_{j=1}^{N}}
[{\mathbf{W}_{\mathrm{p}}}]_{j k}\;
e_{b,j}\;
\tilde{w}_{b,j},
\label{eq:block_alpha_beta_delta_d}
\end{align}
\end{subequations}

\noindent
with $[{\mathbf{W}_{\mathrm{p}}}]_{jk}$ denoting the $(j,k)$th entry of the {permuted, normalized WHT matrix} (hence $[{\mathbf{W}_{\mathrm{p}}}]_{jk}\in\{\pm 1/\sqrt{N}\}$), $\mu_i$ as in \eqref{eq:block_alpha_beta_delta_b}, and $e_{b,j}$ given by \eqref{eq:mmse_coef}. {Applying $\mathbf{P}_{s}^{H}$ reverses the subcarrier permutation while
preserving the Euclidean norm. In \eqref{eq:block_alpha_beta_delta_c}
and \eqref{eq:block_alpha_beta_delta_d}, the channel gains, equalizer
coefficients, and noise samples are indexed in this restored order
from $1$ to $N$. The resulting effective instantaneous SINR is given by:}

\begin{equation}
\gamma_{b,k}
=
\frac{\alpha^{2}\,\mathcal{E}_{s}}
{\operatorname{Var}\{\beta_k\}+\operatorname{Var}\{\delta_k\}},
\label{eq:gamma_b_k}
\end{equation}

\newcommand{\wc}[2]{[{\mathbf{W}_{\mathrm{p}}}]_{#1,#2}}

\begin{equation}
\begin{split}
&= \frac{\alpha^{2}\,\mathcal{E}_{s}}{%
\Biggl[
\left(
{\sum_{\substack{i=1\\ i\neq k}}^{N}}
\Bigl[
  {\sum_{j=1}^{N}}
  \wc{j}{k}\,\wc{j}{i}\,\mu_{j}
\Bigr]^2
\right)\mathcal{E}_{s}
}\\
&\quad+\; \frac{\sigma_b^{2}}{N}{\sum_{j=1}^{N}}
\frac{\bigl|h^{F}_{ab,j}\bigr|^{2}}
     {\bigl(\bigl|h^{F}_{ab,j}\bigr|^{2}+\sigma_b^{2}\bigr)^{2}}
\Biggr] .
\end{split}
\label{eq:gamma_b_k_expanded}
\end{equation}

For conventional OFDM  (${\mathbf{W}_{\mathrm{p}}}=\bm{I}_N$ and $\mathbf{P}_{s}=\bm{I}_N$), the interference free per-subcarrier SNR at Bob reduces to:
\begin{equation}
\gamma_{b,k}^{\text{(OFDM)}}
= \frac{\bigl|h^{F}_{ab,k}\bigr|^{2}\,\mathcal{E}_{s}}{\sigma_b^{2}} .
\label{eq:snr_ofdm_bk}
\end{equation}

\subsection{STATISTICS OF THE EFFECTIVE SINR AT EVE}
\label{ssec:eve_effective_sinr_statistics}

Following Kerckhoffs' principle, Eve is assumed to know the proposed scheme
details, but not the correct seed-controlled transformation. The following analysis evaluates Eve when she uses mismatched estimates of the P-WHT spreading matrix and the subcarrier index permutation pattern. To model this mismatch, let  \({\widehat{\mathbf{W}}_{\mathrm{p},e}}\)
and \(\widehat{\mathbf{P}}_{s,e}\) denote Eve's estimated P-WHT matrix and
estimated subcarrier index permutation matrix, respectively. {The following analysis assumes that Eve's estimated composite
transformation differs from the legitimate one, i.e.,
$\widehat{\mathbf{P}}_{s,e}\widehat{\mathbf{W}}_{\mathrm{p},e}
\neq \mathbf{P}_{s}\mathbf{W}_{\mathrm{p}}$.
}

Eve's frequency domain received signal after CP removal and DFT can be written as follows:
\begin{equation}
\mathbf{y}_{e}
=
\mathbf{H}_{ae}^{F}
\mathbf{P}_{s}
{\mathbf{W}_{\mathrm{p}}}
\mathbf{s}
+
\tilde{\mathbf{w}}_{e}.
\label{eq:eve_received_freq_sop}
\end{equation}
Eve applies one-tap MMSE equalization using her own Alice-Eve channel. The
equalizer coefficient on the \(n\)th subcarrier is given by
\begin{equation}
e_{e,n}
=
\frac{\left(h_{ae,n}^{F}\right)^*}
{\left|h_{ae,n}^{F}\right|^2+\sigma_e^2},
\qquad {n=1,\ldots,N}.
\label{eq:eve_mmse_coef}
\end{equation}
Let $\mathbf{E}_{e}$
denote Eve's diagonal MMSE equalization matrix. Accordingly, Eve's equalized
frequency domain vector is defined as

\begin{equation}
{
\tilde{\mathbf{y}}_{e}
=
\mathbf{E}_{e}\mathbf{y}_{e}.
}
\label{eq:eve_equalized_vector}
\end{equation}
After equalization, Eve attempts to undo the transmitter side waveform transformations using her
estimated inverse transformation. Therefore, her post-processed symbol vector at the
demodulator input is given by
\begin{equation}
\widehat{\mathbf{s}}_{e}
=
{\widehat{\mathbf{W}}_{\mathrm{p},e}}{}^{H}
\widehat{\mathbf{P}}_{s,e}^{H}
\tilde{\mathbf{y}}_{e}.
\label{eq:eve_postprocessed_vector}
\end{equation}
Substituting \eqref{eq:eve_received_freq_sop} and
\eqref{eq:eve_equalized_vector} into \eqref{eq:eve_postprocessed_vector} gives

\begin{equation}
\widehat{\mathbf{s}}_{e}
=
\mathbf{A}_{e}
\mathbf{s}
+
\boldsymbol{\nu}_{e},
\label{eq:eve_equivalent_model}
\end{equation}
where
\(\mathbf{A}_{e}
=
{\widehat{\mathbf{W}}_{\mathrm{p},e}}{}^{H}
\widehat{\mathbf{P}}_{s,e}^{H}
\mathbf{E}_{e}
\mathbf{H}_{ae}^{F}
\mathbf{P}_{s}
{\mathbf{W}_{\mathrm{p}}}\)
is Eve's equivalent mismatched end-to-end matrix, and
\(\boldsymbol{\nu}_{e}
=
{\widehat{\mathbf{W}}_{\mathrm{p},e}}{}^{H}
\widehat{\mathbf{P}}_{s,e}^{H}
\mathbf{E}_{e}
\tilde{\mathbf{w}}_{e}\)
is the filtered noise vector.

Let \(a_{e,k,m}=[\mathbf{A}_{e}]_{k,m}\) and
\(\nu_{e,k}=[\boldsymbol{\nu}_{e}]_k\). Then the \(k\)th post-processed symbol at Eve
is
\begin{equation}
\widehat{s}_{e,k}
=
a_{e,k,k}s_k
+
{\sum_{\substack{m=1\\m\neq k}}^{N}}
a_{e,k,m}s_m
+
\nu_{e,k}.
\label{eq:eve_mismatched_output}
\end{equation}
The first term in \eqref{eq:eve_mismatched_output} is the useful component aligned
with \(s_k\), the second term is the residual inter-symbol/subcarrier interference
{due to fading, equalization, and transformation mismatch}, and the third term is the
filtered receiver noise.

Assuming independent zero-mean QAM symbols with
\(\mathbb{E}\{|s_k|^2\}=\mathcal{E}_s\), the effective post-processing  SINR at Eve
at the \(k\)th subcarrier is given by
\begin{equation}
\gamma_{e,k}
=
\frac{
\left|a_{e,k,k}\right|^2\mathcal{E}_{s}
}{
\mathcal{E}_{s}
{\sum_{\substack{m=1\\m\neq k}}^{N}}
\left|a_{e,k,m}\right|^2
+
\sigma_e^2
{\sum_{n=1}^{N}}
\left|
\left[
{\widehat{\mathbf{W}}_{\mathrm{p},e}^{H}}
\widehat{\mathbf{P}}_{s,e}^{H}
\right]_{k,n}
e_{e,n}
\right|^2
}.
\label{eq:gamma_e_k}
\end{equation}
If Eve does not attempt to invert the transmitter side waveform transformations, this case can be modeled by setting \({\widehat{\mathbf{W}}_{\mathrm{p},e}}=\mathbf{I}_{N}\) and
\(\widehat{\mathbf{P}}_{s,e}=\mathbf{I}_{N}\) in
\eqref{eq:eve_equivalent_model} and \eqref{eq:gamma_e_k}; however, the actual
transformations \({\mathbf{W}_{\mathrm{p}}}\)  and \(\mathbf{P}_{s}\) remain embedded
in the received signal. {Conversely, if
$\widehat{\mathbf{P}}_{s,e}\widehat{\mathbf{W}}_{\mathrm{p},e}
=\mathbf{P}_{s}\mathbf{W}_{\mathrm{p}}$,
Eve has the correct combined transformation, and the transformation
mismatch is removed.} Residual off-diagonal terms may still arise because different
subcarriers experience different fading gains and MMSE equalization does not
perfectly invert the channel.

\noindent\textit{Remark:}
For simplicity, the above derivation is written for one representative channel
realization. In the SOP analysis, the same SINR calculation is repeated over
multiple independent channel realizations.

\subsection{BEP ANALYSIS AT BOB}
\label{ssec:bob_bep_analysis}

{The distribution of $\gamma_b$ is characterized through Monte Carlo simulations.
For each considered SNR, $n=2\times10^{4}$ samples of $\gamma_b$ are
generated, and representative nonnegative distributions commonly used
in wireless channel modeling are fitted to the simulated data
~\cite{GoF_Book_simon2004digital,GoF_common}.
The IG distribution is included among the candidate models because of
its positive support and its suitability for the right-skewed behavior
observed in the effective SINR samples. The fitted IG parameters
$(\mu,\lambda)$ are reported in Table~\ref{tab:IG_params}.
As a representative example,
Fig.~\ref{fig:SNR_PDFs}\subref{fig:IG_Distribution} compares the
empirical probability density
function (PDF) and the fitted IG model at $25$~dB. For reference,
Fig.~\ref{fig:SNR_PDFs}\subref{fig:Exp_Distribution} shows the
exponential per-subcarrier SNR distribution of conventional OFDM under
Rayleigh fading.

\begin{table*}[!t]

\centering
\caption{{Goodness-of-fit comparison of the considered distributions for $\gamma_b$. Bold entries denote the best fit at each SNR.}}
\label{tab:IG_gof}

\footnotesize
\renewcommand{\arraystretch}{0.95}
\setlength{\tabcolsep}{5pt}

\begin{tabular*}{0.98\textwidth}
{@{\extracolsep{\fill}}c l | c c c c c c@{}}
\hline
\multicolumn{2}{c|}{\textbf{SNR (dB)}} &
\textbf{0} & \textbf{5} & \textbf{10} &
\textbf{15} & \textbf{20} & \textbf{25} \\
\hline

\multirow{5}{*}{KS ($D_{\mathrm{KS}}$)}
& IG
& 0.0300 & \textbf{0.0167}  & \textbf{0.0146} & \textbf{0.0103}
& \textbf{0.0098} & \textbf{0.0192} \\
& Nakagami
& 0.0377 & 0.0457 & 0.0641 & 0.0812 & 0.0939 & 0.0902 \\
& Gamma
& \textbf{0.0049} & 0.0227 & 0.0294 & 0.0417
& 0.0486 & 0.0503 \\
& Rayleigh
& 0.1272 & 0.1186 & 0.0862 & 0.0778 & 0.1312 & 0.1801 \\
& Weibull
& 0.0415 & 0.0506 & 0.0594 & 0.0640 & 0.0648 & 0.0536 \\
\hline

\multirow{5}{*}{AD ($A^{2}$)}
& IG
& 36.2 &\textbf{9.9}  & \textbf{6.4} & \textbf{3.3}
& \textbf{2.7} & \textbf{15.1} \\
& Nakagami
&51.5  & 85.1 & 171.7 & 278.4 & 353.2 & 342.2 \\
& Gamma
& \textbf{0.6} & 20.3 & 36.8 & 72.0 & 97.9 & 92.9 \\
& Rayleigh
& 655.2 & 554.9 & 320.4 & 269.2 & 674.5 & 1414.0 \\
& Weibull
& 96.7 & 156.8 & 218.0 & 248.8 & 231.4 & 170.6 \\
\hline

\multirow{5}{*}{RMSE}
& IG
&0.0175  & \textbf{0.0089} & \textbf{0.0072} & \textbf{0.0051}
& \textbf{0.0043} & \textbf{0.0113} \\
& Nakagami
& 0.0213 & 0.0270 & 0.0388 & 0.0500 & 0.0572 & 0.0564 \\
& Gamma
& \textbf{0.0021} &0.0133  & 0.0174 & 0.0245
& 0.0290 & 0.0283 \\
& Rayleigh
& 0.0725 & 0.0649 & 0.0461 & 0.0481 & 0.0830 & 0.1151 \\
& Weibull
& 0.0263 & 0.0337 & 0.0399 & 0.0429 & 0.0417 & 0.0355 \\
\hline

\multirow{5}{*}{$\Delta\mathrm{AIC}$}
& IG
&485 & \textbf{0}  & \textbf{0} & \textbf{0}
& \textbf{0} & \textbf{0} \\
& Nakagami
& 753  & 991 & 2086 & 3258 & 3835 & 3475 \\
& Gamma
& \textbf{0} & 193& 393 & 883 & 1113 & 868 \\
& Rayleigh
& 3996 & 3746 & 3143 & 3268 & 4603 & 6480 \\
& Weibull
& 1298 & 1941 & 2749 & 3160 & 2911 & 2075 \\
\hline
\end{tabular*}
\end{table*}

The fitted models are quantitatively compared at each SNR using
complementary goodness-of-fit and model-selection measures. These
include the Kolmogorov-Smirnov (KS) distance~\cite{GoF_KS_103017},
the Anderson-Darling (AD) statistic~\cite{GoF_AD_126682}, the cumulative distribution function (CDF)
root-mean-square error (RMSE), and the Akaike information criterion
(AIC)~\cite{GoF_AIC_BICburnham2004multimodel}. The KS distance measures
the maximum deviation between the empirical and fitted CDFs, whereas
the AD statistic gives greater weight to tail deviations and the
CDF-RMSE measures the average CDF discrepancy. For AIC-based model
comparison, we use
$\Delta\mathrm{AIC}=\mathrm{AIC}-\mathrm{AIC}_{\min}$, where
$\Delta\mathrm{AIC}=0$ denotes the preferred candidate.

The results in Table~\ref{tab:IG_gof} show that the Gamma distribution
provides the best fit at $0$~dB, whereas the IG distribution is
consistently preferred from $5$ to $25$~dB according to all four
metrics. Thus, although IG is not the best-fitting model over the
entire SNR range, it provides the most consistent fit across the
considered operating points. Accordingly, the IG model is adopted for
the semi-analytical BEP evaluation, while its closed-form MGF enables
tractable numerical computation.

}

Let $X\sim IG(\mu,\lambda)$. The corresponding PDF is given by
\cite{IG_Ref_chhikara2024inverse}:

\begin{equation}
f_X(x;\mu,\lambda) \;=\; \left( \frac{\lambda}{2\pi x^3} \right)^{\tfrac{1}{2}}
   \exp\!\left( -\frac{\lambda(x-\mu)^2}{2\mu^2 x} \right), 
   \label{eq:pdf_IG}
\end{equation}
where $\mu > 0$ denotes the mean, $\lambda > 0$ is the shape parameter, and its support is $x \in (0,\infty)$.

{Under the fitted IG approximation, the MGF of $\gamma_{b}$ has the following closed form expression:}   
\begin{equation}
M_{\gamma_{b}}(t) \;=\; 
\exp\!\left(
\frac{\lambda}{\mu}
\left[
1 - \sqrt{\,1 - \frac{2\mu^{2}}{\lambda}\,t}
\right]
\right), 
\end{equation}
which holds for $t < \tfrac{\lambda}{2\mu^{2}}$, ensuring that the square-root argument remains nonnegative and the MGF is well defined. The average symbol error probability (SEP) for $M$-QAM \cite{MQAM_Formula_srinivasan2020wireless} is calculated as follows:

\begin{equation}
\begin{split}
P_s^{(M\text{-QAM})}
&= \frac{4}{\pi} \left( 1 - \frac{1}{\sqrt{M}} \right) 
   \int_{0}^{\pi/2} 
   M_{\gamma_b}\!\left( -\frac{g}{\sin^2 \phi} \right) d\phi \\[6pt]
&\quad-\; \frac{4}{\pi} \left( 1 - \frac{1}{\sqrt{M}} \right)^{2} 
   \int_{0}^{\pi/4} 
   M_{\gamma_b}\!\left( -\frac{g}{\sin^2 \phi} \right) d\phi ,
\end{split}
\label{eq:Ps_MQAM}
\end{equation}
where $g = \tfrac{3}{2(M-1)}$, and for Gray-coded square $M$-QAM, the average BEP is well approximated by
$P_b \approx P_s^{(M\text{-QAM})}/\log_2 M$. We calculate \eqref{eq:Ps_MQAM} using standard numerical integration methods by considering \eqref{eq:pdf_IG}.

\subsection{SOP ANALYSIS}
\label{ssec:SOP_analysis}

The {SOP} is evaluated for a prescribed target secrecy rate threshold \(R_s\). A secrecy outage occurs when the instantaneous {secrecy rate} falls below \(R_s\).  For the \(i\)th channel realization, let \(\gamma_{b,k}^{(i)}\) and
\(\gamma_{e,k}^{(i)}\) denote the {post-processing effective SINR} values obtained by
evaluating  \eqref{eq:gamma_b_k} and
\eqref{eq:gamma_e_k}. {These SINRs include residual interference.} Hence, the corresponding instantaneous {rates} of Bob and Eve are evaluated as under:

\begin{equation}
{R_b^{(i)}}
=
\frac{1}{N}
{\sum_{k=1}^{N}}
\log_2\left(1+\gamma_{b,k}^{(i)}\right),
\label{eq:Bob_capacity_OFDM}
\end{equation}
and
\begin{equation}
{R_e^{(i)}}
=
\frac{1}{N}
{\sum_{k=1}^{N}}
\log_2\left(1+\gamma_{e,k}^{(i)}\right).
\label{eq:Eve_capacity_OFDM}
\end{equation}
{As is common in the PLS literature~\cite{OFDM_SIS_Ertugrul_8093591,PLS_SOP_Marzban2019SCFDMA}, the rates of Bob and Eve are obtained from their effective SINRs. After the inverse transformation, each symbol is detected separately and the residual interference is treated as noise~\cite{PLS_SOP_tse2005fundamentals}. The rate of Eve corresponds to the adopted receiver and not to an optimal eavesdropper. Hence, the difference of the two rates is an achievable secrecy rate under the adopted receivers, not the secrecy capacity. Accordingly, the instantaneous secrecy rate is defined as
}

\begin{equation}
{R_{\mathrm{sec}}^{(i)}}
=
\left[
{R_b^{(i)}}-{R_e^{(i)}}
\right]^+,
\label{eq:instantaneous_secrecy_rate}
\end{equation}
where \([x]^+=\max(x,0)\). For a target \(R_s>0\), the {SOP} is defined as
\begin{equation}
P_{\mathrm{out}}(R_s)
=
\Pr\left({R_{\mathrm{sec}}^{(i)}}<R_s\right).
\label{eq:SOP_definition}
\end{equation}
Thus, a lower value of \(P_{\mathrm{out}}(R_s)\) indicates a higher probability that
{the instantaneous secrecy rate is at least \(R_s\) under the adopted receiver models.}   The SOP is estimated over \(N_{\mathrm{MC}}\) independent channel realizations as under:
\begin{equation}
\widehat{P}_{\mathrm{out}}(R_s)
=
\frac{1}{N_{\mathrm{MC}}}
\sum_{i=1}^{N_{\mathrm{MC}}}
\mathbf{1}
\left\{
{R_{\mathrm{sec}}^{(i)}}<R_s
\right\},
\label{eq:SOP_MC_estimator}
\end{equation}
where \(N_{\mathrm{MC}}\) denotes the total number of Monte Carlo trials, and
\(\mathbf{1}\{\cdot\}\) is the indicator function, which equals one if
\({R_{\mathrm{sec}}^{(i)}}<R_s\) and zero otherwise. Since \(R_s>0\), the outage condition \({R_{\mathrm{sec}}^{(i)}}<R_s\) can equivalently be written as

\begin{equation}
\frac{1}{N}
{\sum_{k=1}^{N}}
\log_2
\left(
\frac{1+\gamma_{b,k}^{(i)}}{1+\gamma_{e,k}^{(i)}}
\right)
<R_s .
\label{eq:SOP_equivalent_condition}
\end{equation}

\section{PERFORMANCE EVALUATION}
\label{sec:Perf}
In this section, computer simulation results and semi-analytical findings are presented, and the proposed scheme is compared with benchmark schemes. The CSI-based seed extraction process is first analyzed, followed by the BER performance evaluation of the legitimate receiver, Bob, and the eavesdropper, Eve. The SOP is also assessed under the specified setup. Finally, the section concludes with computational complexity, seed establishment overhead, and security analysis of the proposed PLS-enhanced transceiver.

\subsection{SIMULATION SETUP AND BENCHMARK SCHEMES}
\label{sub_sec_Bennchmark Scchems}
Computer simulation results are reported in this subsection to analyze the performance of the proposed scheme. The simulation parameters are summarized in Table~\ref{tab:SimMetrics}. An OFDM system with $N=128$ subcarriers, a CP of length $L_{\mathrm{cp}}=32$, and $M=4$-QAM modulation is employed. Both Bob and Eve are assumed to experience channels with the same number of taps. The simulated SNR is defined as $\mathrm{SNR}=\mathcal{E}_s/\sigma^2$ and is reported in dB scale, where $\sigma^2\in\{\sigma_b^2,\sigma_e^2\}$ denotes the noise variance at Bob and Eve, respectively.
For performance comparison, two PLS schemes and one conventional baseline are considered:

\begin{enumerate}
    \item Benchmark-1\cite{XOR_BenchMark_8689193}:
    In this OFDM scheme, input bits are partitioned and combined via symbol-wise XOR, and subcarriers are sorted by their instantaneous channel gains. Stronger subcarriers carry original bits while weaker ones carry XORed bits. This scheme assumes perfect CSI knowledge at both Alice and Bob for subcarrier ordering.

\item Benchmark-2~\cite{Encrypted_OFDM_Mohammed_2024}: 
In this encrypted-OFDM scheme, the OFDM waveform is modified in the time domain using a shared secret key, thereby disrupting the conventional OFDM structure and orthogonality. Bob reconstructs and decodes the encrypted waveform using the shared key, while Eve observes an obfuscated, noise like signal that can't be decoded without the key.

    \item Conventional OFDM without any security features is also included as a reference {to assess the BER and SOP performance of the proposed scheme}.
\end{enumerate}

These baselines are selected for their relevance and suitability in providing a balanced and fair comparison with the proposed seed-controlled  {P-WHT} and subcarrier index permutation approach.

\begin{table}[!t]
\renewcommand{\arraystretch}{1.15}
\setlength{\tabcolsep}{4pt}
\caption{Simulation Parameters}
\label{tab:SimMetrics}
\label{tab:CSISeedParams}
\centering
\footnotesize
\begin{tabular}{@{}l l@{}}
\hline
\textbf{Parameter} & \textbf{Setting} \\
\hline
\multicolumn{2}{@{}l}{\textit{(a) OFDM system and channel}} \\
Symbol energy normalization ($\mathcal{E}_s$) & $1$ \\
Channel taps ($L$) & $5$ \\
Cyclic prefix length ($L_{\mathrm{cp}}$) & $32$ \\
FFT size (subcarriers, $N$) & $128$ \\
Modulation order ($M$) & $4$-QAM \\
Target secrecy rate for SOP & $R_s=1$~bit/s/Hz \\[2pt]
\multicolumn{2}{@{}l}{\textit{(b) CSI-based seed extraction}} \\
Probed subcarriers ($N_p$) & $128$ \\
Sparse-pair stride ($J$) & $1$ \\
Sparse-pair offsets ($\Delta$) & $\{7:2:23\}$ \\
Total phase-difference features ($N_d$) & $1017$ \\
Quantization groups ($G$) & $12$ \\
CSI preprocessing window ($W$) & $\{1,5,9,13\}$ \\
BCH code parameters $(n_c,k_c,t_c)$ & $(63,45,3)$ \\
Chase test positions per block ($p$) & $6$ \\
Representative NIST-test setting & $W=9$, $p=6$, SNR $=25$~dB \\
Eve channel correlation ($\psi$) & {$\{0,0.3,0.6,0.9,0.95,1\}$} \\
\hline
\end{tabular}
\end{table}

\subsection{CSI-BASED SEED EXTRACTION ANALYSIS}
\label{ssec:csi_seed_validation}

This subsection evaluates the CSI-based seed extraction stage used to generate the session seed for the proposed transceiver. The following results examine reliable bit generation, final seed agreement, and the statistical randomness of the generated seeds.

\begin{figure}
    \centering
    \includegraphics[width=0.48\textwidth]{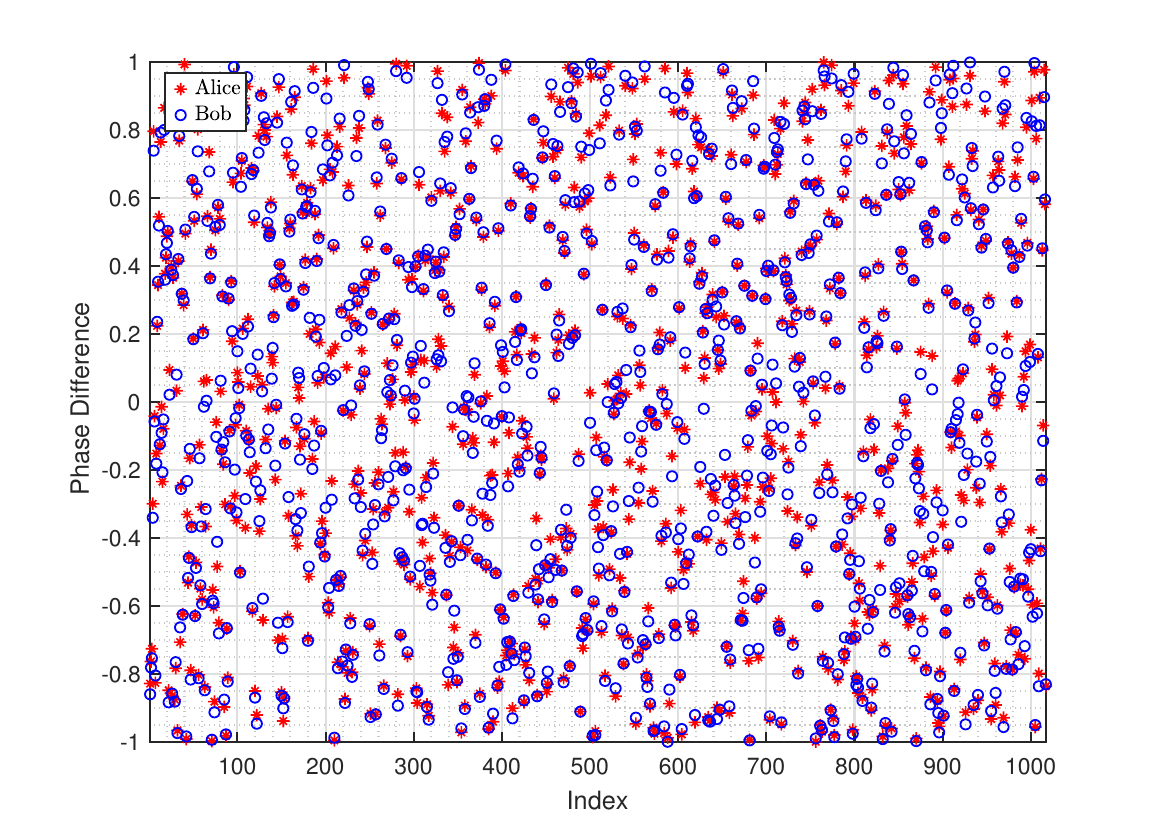}
  \caption{Interleaved phase difference features of Alice and Bob in one CSI acquisition at $25$~dB SNR with $W=9$.}
        \label{fig:phase_interleaved}
\end{figure}

{Fig.~\ref{fig:phase_interleaved} shows the $N_d$ interleaved phase difference features of Alice and Bob for one CSI acquisition at $25$~dB SNR with $W=9$. Owing to the interleaving, adjacent indices correspond to randomly located subcarrier pairs; hence, the features exhibit no visible trend. The two sequences nearly coincide owing to channel reciprocity, which yields nearly identical bits after quantization.}

\begin{figure}[!t]
    \centering
    \includegraphics[width=0.5\textwidth]{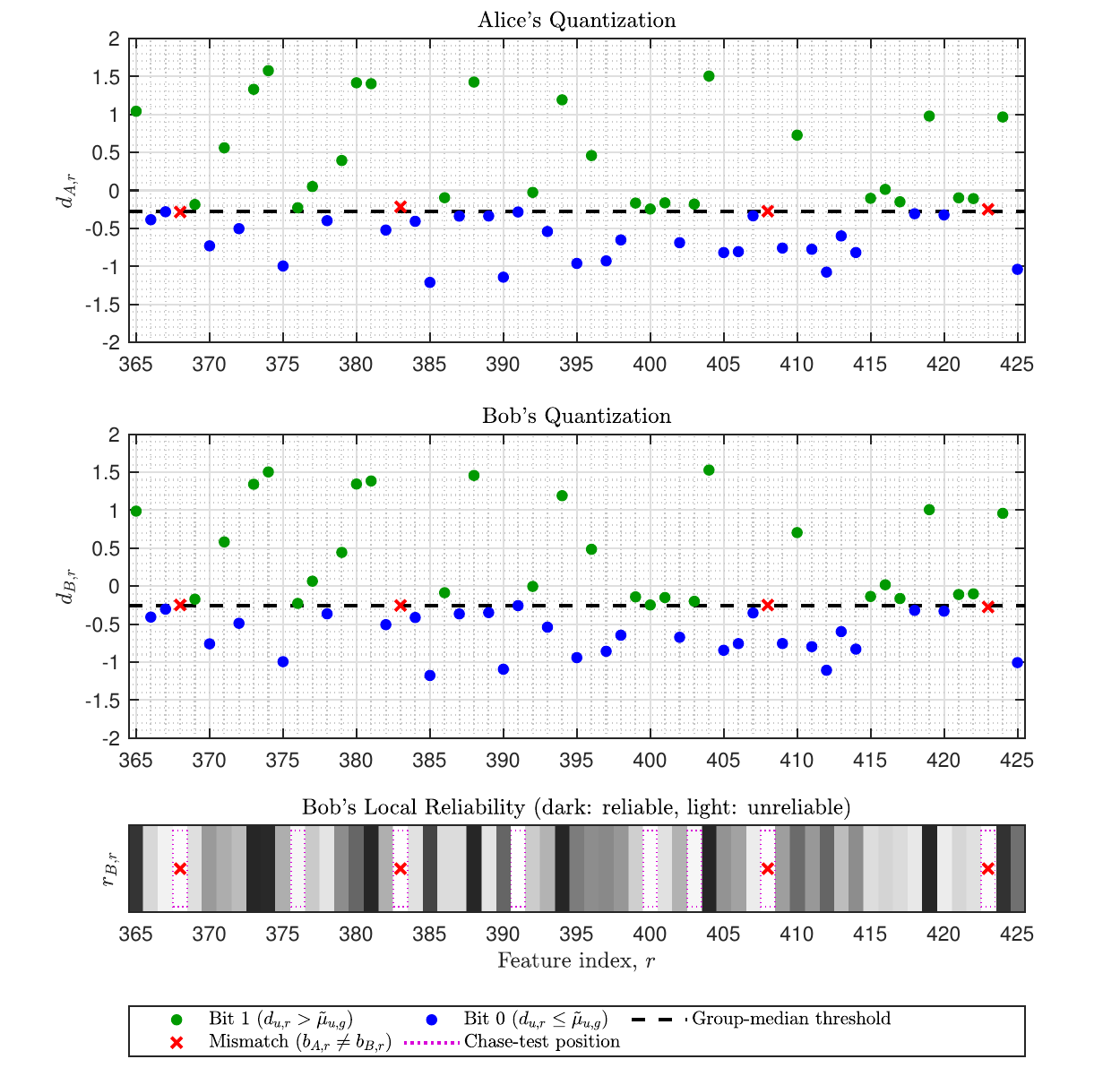}
    \caption{{Representative zoomed view of group-median quantization at Alice and Bob, together with Bob's local reliability and the selected Chase test positions.}}
    \label{fig:Quantization_Taps}
\end{figure}

{Fig.~\ref{fig:Quantization_Taps} shows the quantization of a representative zoomed interval of one group at $25$~dB SNR with $W=9$. Alice and Bob each compare their features $d_{A,r}$ and $d_{B,r}$ with their own group median $\tilde\mu_{u,g}$ and assign one bit per feature using \eqref{eq:mean_quantizer}. After CSI preprocessing and phase sanitization, the features of Alice and Bob follow nearly the same trend across the group; hence, most bits agree. The few mismatches occur where the features lie close to the threshold. The bottom subplot shows Bob's local reliability score $r_{B,r}$ in \eqref{eq:local_reliability}. The mismatched positions have the lowest scores and fall inside the Chase test positions selected by Bob, so they can be corrected during reconciliation. The same procedure is applied to all $N_d$ features and all $G$ groups.}

\begin{figure}[!t]
    \centering
    \includegraphics[width=0.48\textwidth]{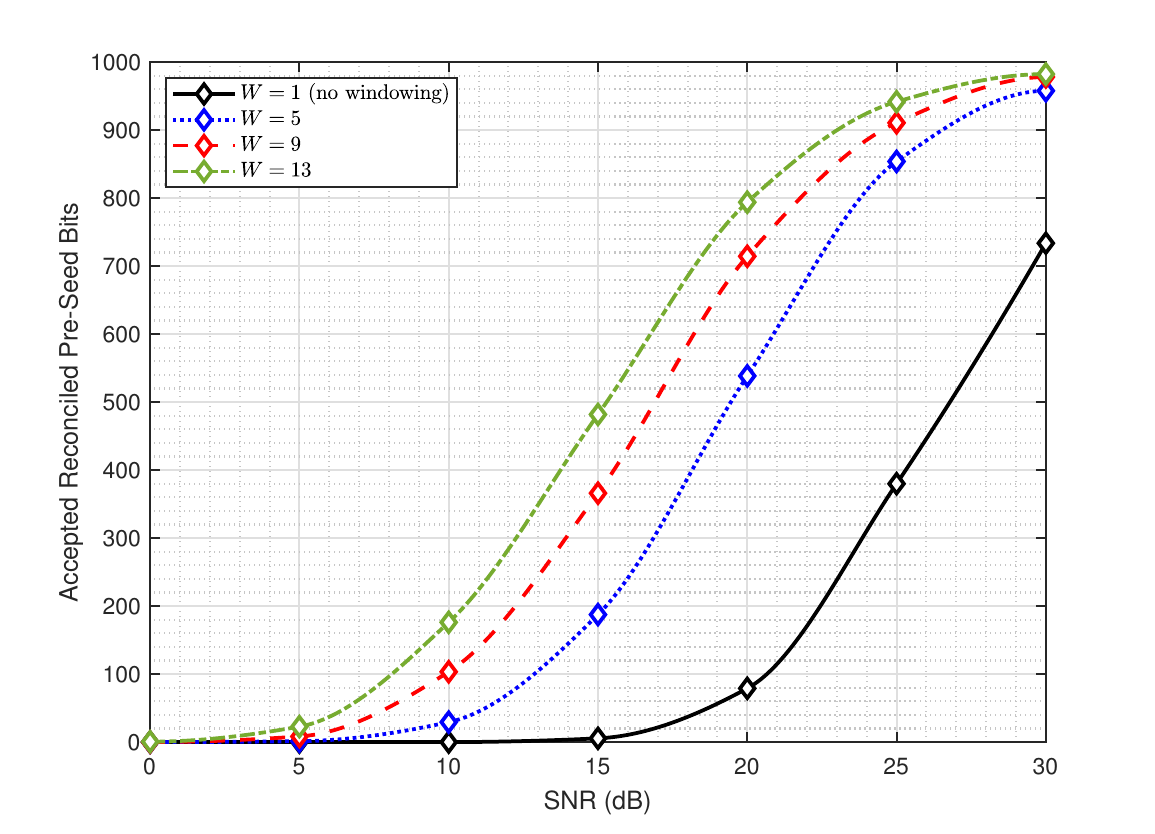}
   \caption{{Accepted reconciled pre-seed bit yield per CSI acquisition versus SNR for different CSI preprocessing windows $W$.}}
    \label{fig:preseed_yield}
\end{figure}

{Fig.~\ref{fig:preseed_yield} presents the accepted reconciled pre-seed bit yield per CSI acquisition versus SNR for different preprocessing windows $W$. As SNR increases, fewer bits of $\mathbf{b}_{A}$ and $\mathbf{b}_{B}$ differ; hence, more blocks are corrected and the yield increases. Without preprocessing ($W=1$), the yield remains low and reaches only about $380$ bits at $25$~dB. Increasing $W$ suppresses the estimation noise and shifts the curves to lower SNR. At $25$~dB, the yield reaches approximately $854$, $911$, and $942$ bits for $W=5$, $9$, and $13$.}

\begin{figure}[!t]
    \centering
    \includegraphics[width=0.5\textwidth]{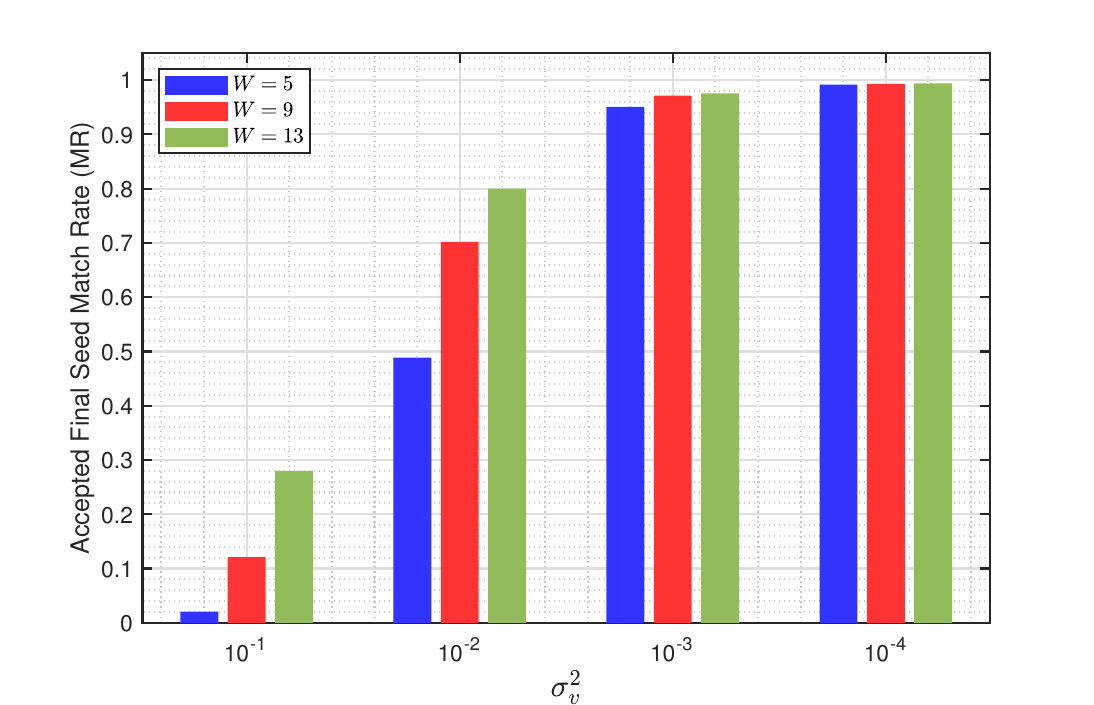}
    \caption{{Accepted final seed match rate versus effective CSI estimation disturbance ($\sigma_v^2$) for different CSI preprocessing windows $W$.}}
    \label{fig:csi_variance_seed_match}
\end{figure}

{Fig.~\ref{fig:csi_variance_seed_match} shows the accepted final seed match rate versus the effective CSI estimation disturbance ($\sigma_v^2$) for different preprocessing windows $W$. As $\sigma_v^2$ decreases from $10^{-1}$ to $10^{-4}$, the perturbations in $\hat{h}_{A,\kappa_i}^{F}$ and $\hat{h}_{B,\kappa_i}^{F}$ become weaker, so fewer bits of $\mathbf{b}_{A}$ and $\mathbf{b}_{B}$ differ and the match rate increases for all $W$. Larger windows provide higher match rates under strong CSI disturbances, whereas the gap among different $W$ values vanishes as $\sigma_v^2$ becomes small.}

\begin{figure}[!t]
    \centering
    \includegraphics[width=0.5\textwidth]{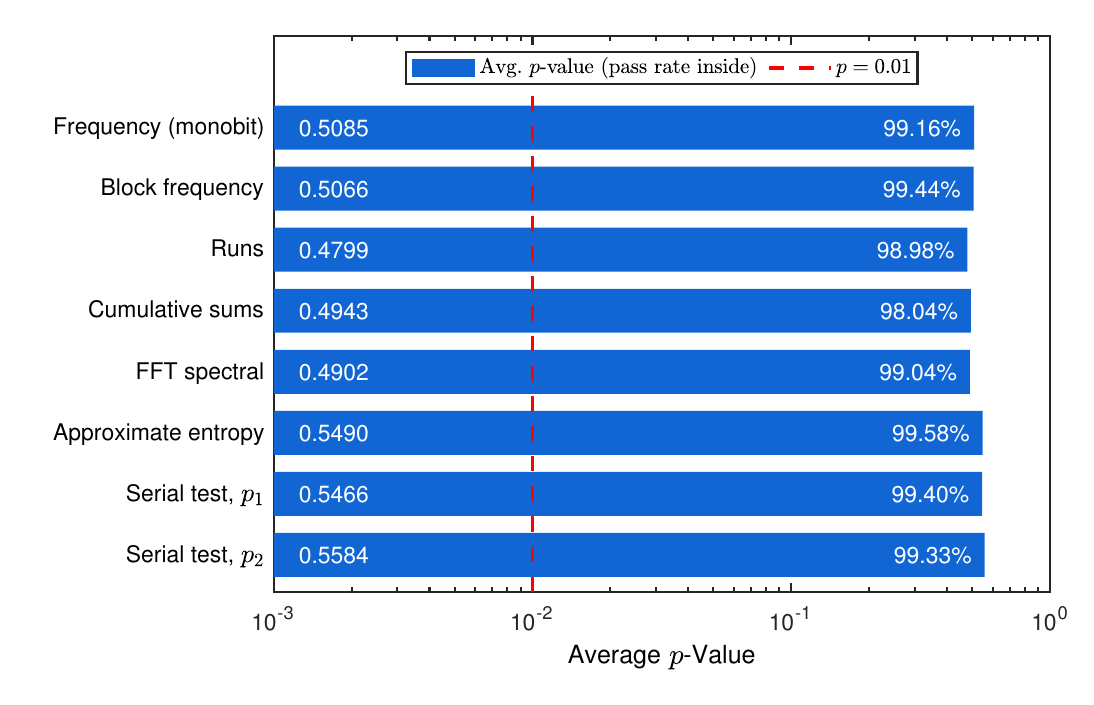}
    \caption{{NIST statistical assessment of the reconciled bits before PA: average $p$-value and pass rate of each test.}}
    \label{fig:NIST_Fig}
\end{figure}

{To assess the statistical quality of the reconciled bits before PA,
selected tests from the NIST statistical test suite~\cite{NIST_SP80022_Rukhin_2001}
were applied by following the procedure in~\cite{Phase_Yuan2024_MultisubcarrierPhaseDifference}.
Each accepted acquisition provides one test sequence, i.e., its reconciled
sequence $\hat{\mathbf{b}}$ of $N_b=1008$ bits.
Using the parameters in Table~\ref{tab:CSISeedParams}, $10{,}080$ CSI realizations
were generated at $25$~dB SNR, and the first $4800$ accepted sequences were
divided into $48$ sets of $100$ sequences.
Since each sequence has $1008$ bits, the block frequency test uses blocks
of $128$ bits, and the approximate entropy and serial tests use patterns of $3$
and $6$ bits, respectively, which satisfy the input-size recommendations
in~\cite[Sec.~2]{NIST_SP80022_Rukhin_2001}.

Fig.~\ref{fig:NIST_Fig} summarizes the results.
The average $p$-value is the mean over the $4800$ sequences, and the pass rate
is the percentage of sequences with $p$-values of at least
$0.01$~\cite[Sec.~4.2]{NIST_SP80022_Rukhin_2001}. For the cumulative sums test,
the forward and reverse $p$-values are both included in the average, and both
must be at least $0.01$ for a sequence to pass.
Following~\cite{Phase_Yuan2024_MultisubcarrierPhaseDifference}, a test is passed
when at least $96$ of the $100$ sequences pass in every set.
All tests pass in all $48$ sets.
For random sequences, the $p$-values are uniformly distributed between $0$
and $1$~\cite[Sec.~4.2]{NIST_SP80022_Rukhin_2001}; hence, their average is
close to $0.5$.
These results do not establish a cryptographic security level.
}

\subsection{RELIABILITY AND SECRECY PERFORMANCE}
\label{ssec:reliability_secrecy}

This subsection evaluates the reliability and secrecy performance of the proposed scheme. The BER results are first presented for Bob and Eve to verify legitimate recovery and eavesdropper degradation. Additional BER results under multiple configurations and different channel tap settings are also provided to highlight the individual effects of {P-WHT} spreading, subcarrier index permutation, and multipath diversity.

\begin{figure}[!t]
    \centering
    \includegraphics[width=0.48\textwidth]{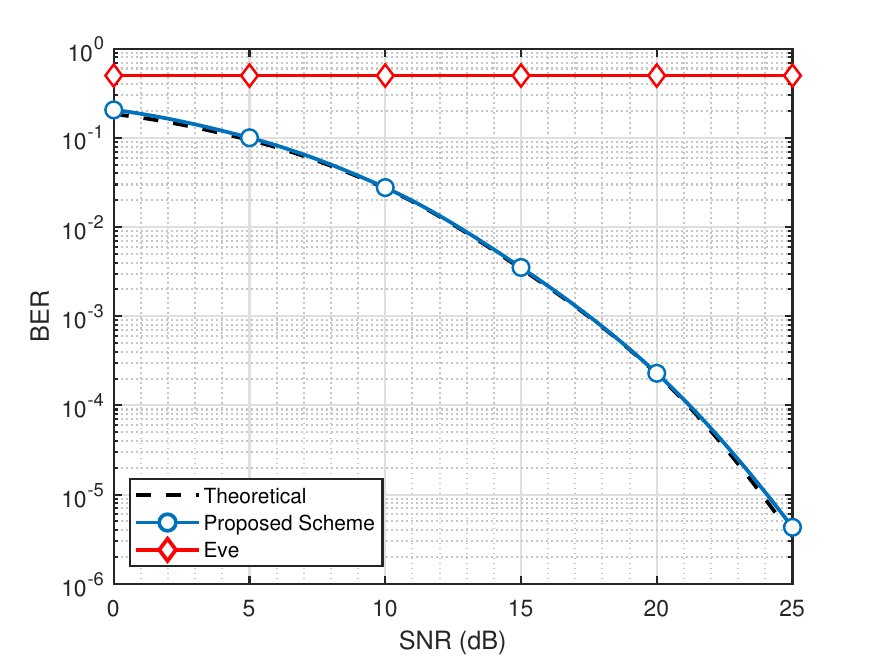}
    \caption{BER versus SNR for the proposed scheme, compared with the theoretical 4-QAM reference and the eavesdropper.}
    \label{fig:ber_vs_snr}
\end{figure}

Fig.~\ref{fig:ber_vs_snr} depicts the BER performance of the proposed PLS-OFDM over a multipath Rayleigh fading channel. With the correct transformation parameters, i.e., the session seed, the WHT row/column permutations, and the frequency domain subcarrier index permutation, Bob achieves a monotonically decreasing BER that closely follows the semi-analytical 4-QAM BEP curve across the SNR range. In contrast, Eve, lacking these parameters, cannot undo the joint de-spreading and inverse permutation operations and therefore effectively resorts to random bit decisions, which yields a near-constant BER of $\approx 0.5$ across the SNR range. Accordingly, the Eve-side BER is used as a measure of detection degradation under the mismatched-seed model; the observed error floor reflects Eve's inability to reconstruct the seed-controlled transformation, rather than an unconditional guarantee against a seed-aware Eve or resistance to other attacks.

\begin{figure}[!t]
    \centering
    \includegraphics[width=0.48\textwidth]{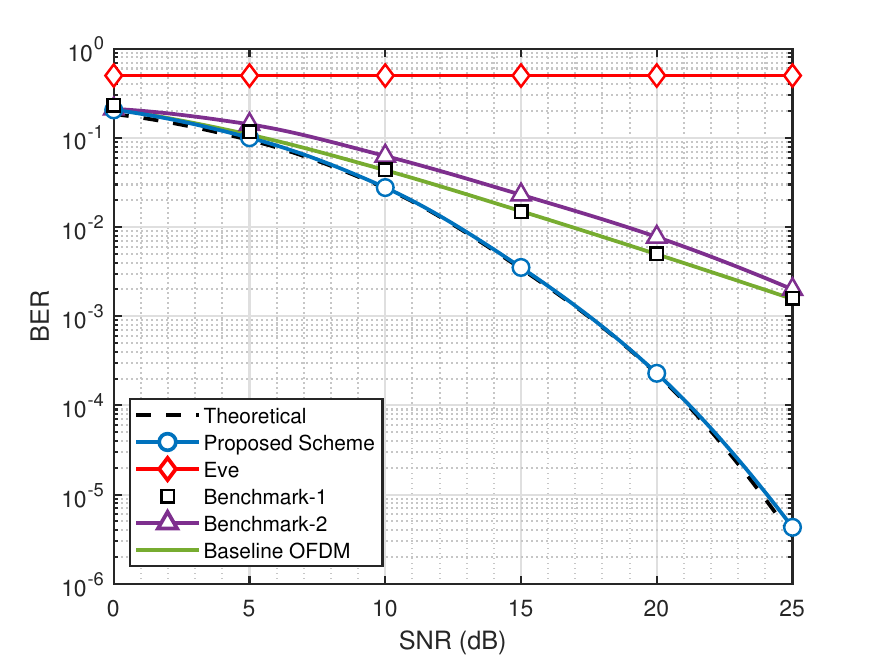}
    \caption{BER versus SNR performance of the proposed scheme compared with benchmark schemes (subcarrier sorting \cite{XOR_BenchMark_8689193} and Encrypted-OFDM \cite{Encrypted_OFDM_Mohammed_2024}) and uncoded OFDM baseline).}
    \label{fig:ber_benchmarks}
\end{figure}

Fig.~\ref{fig:ber_benchmarks} compares the proposed scheme with the benchmark schemes introduced in Section~{\ref{sec:Perf}-}\ref{sub_sec_Bennchmark Scchems}. 
Using $2\times10^{4}$ frames (4-QAM, $N=128$) over Rayleigh fading, the proposed scheme achieves the $10^{-2}$ BER target at $12.47$~dB, whereas conventional OFDM, Benchmark-1, and Benchmark-2 require $16.85$~dB, $16.83$~dB, and $18.82$~dB, respectively. 
This corresponds to SNR savings of approximately $4.4$, $4.3$, and $6.36$~dB. 
At $25$~dB, the proposed scheme attains $\mathrm{BER}=4.30\times10^{-6}$, compared with $1.56\times10^{-3}$, $1.60\times10^{-3}$, and $2.00\times10^{-3}$ for the three benchmarks, respectively.

\begin{figure}[!t]
    \centering
    \includegraphics[width=0.48\textwidth]{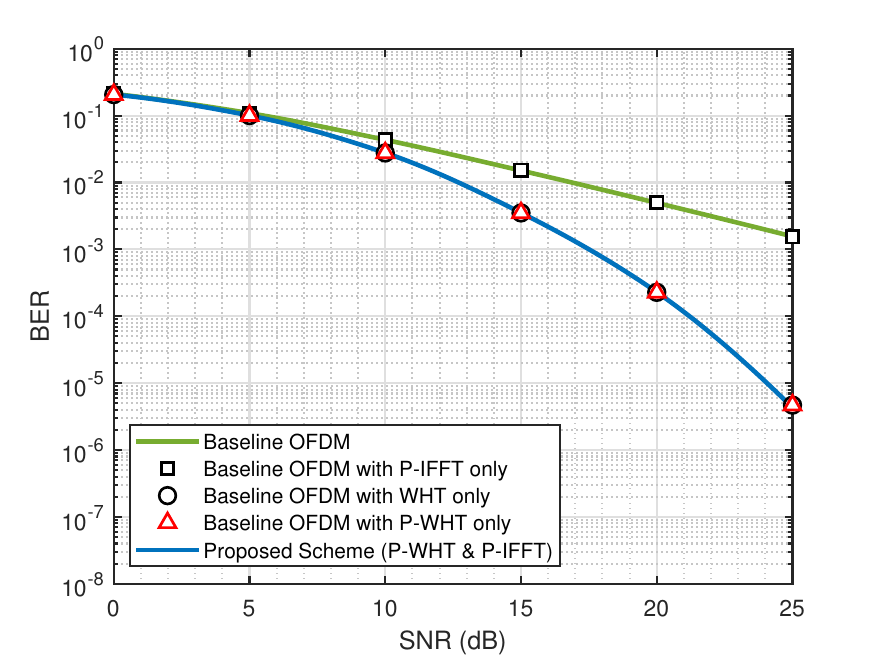}
    \caption{BER vs. SNR of the proposed scheme under multiple configurations.}
    \label{fig:ber_vs_snr_v2}
\end{figure}

The performance gains stem from a channel-independent, unitary precoder coupled with index randomization. The P-WHT is unitary and spreads each QAM symbol across all subcarriers, so every subcarrier carries a linear combination of all symbols. This induces symbol level frequency diversity by averaging subcarrier attenuations, reducing susceptibility to deep fades, while preserving total signal energy. Although unitary precoding does not reduce aggregate noise power, it redistributes it so that the effective post-processing noise variance reflects the average across subcarriers~\cite{PrecoderNoise5310861}.  The subcarrier index permutation alone does not create frequency diversity for uncoded OFDM, it randomizes the placement of the P-WHT spread components across the frequency selective channel. 
Therefore, in the proposed scheme, the observed BER improvement is primarily due to P-WHT spreading with MMSE equalization, whereas the permutation changes the subcarrier mapping and contributes to residual interference when Eve applies a mismatched inverse permutation.

Fig.~\ref{fig:ber_vs_snr_v2} compares the BER performance of the proposed scheme under different configurations. 
The baseline OFDM and baseline OFDM with subcarrier index permutation before the IFFT (P-IFFT) exhibit almost identical BER performance, confirming that the permutation operation is SNR-neutral and does not independently provide BER gain in the uncoded case. 
In contrast, the configurations employing {WHT or P-WHT} spreading show a {nearly identical and} significant BER improvement, demonstrating that the reliability gain mainly originates from {WHT} based symbol spreading combined with MMSE equalization{, while the secret row/column permutation of the P-WHT is also SNR-neutral}. 
The proposed scheme preserves this gain while additionally using seed-controlled subcarrier index permutation {to make recovery dependent on the permutation used by the receiver}.

\begin{table}[!t]

\centering
\caption{{Reliability and security at $25$~dB for an Eve at $\psi=0$ (estimated secret)}}
\label{tab:rel_sec}
\footnotesize
\renewcommand{\arraystretch}{1.15}
\setlength{\tabcolsep}{3pt}

\begin{tabular}{@{}lccc@{}}
\hline
\multirow{2}{*}{\textbf{Configuration}}
& \textbf{Reliability}
& \multicolumn{2}{c}{\textbf{Security}}\\
\cmidrule(lr){2-2}\cmidrule(lr){3-4}
& Bob BER & Eve BER & SOP\\
\hline

\multicolumn{4}{@{}l}{\textit{(a) No secret}}\\
Baseline OFDM
& $1.6\times10^{-3}$ & $1.5\times10^{-3}$ & $0.84$\\
Fixed WHT
& $4.4\times10^{-6}$ & $5.3\times10^{-6}$ & $0.75$\\[2pt]

\multicolumn{4}{@{}l}{\textit{(b) Seed from CSI (Section III-A)}}\\
P-IFFT only
& $1.6\times10^{-3}$ & $0.50$ & $3.2\times10^{-4}$\\
P-WHT only
& $4.4\times10^{-6}$ & $0.50$ & $3.0\times10^{-4}$\\
Proposed
& $4.3\times10^{-6}$ & $0.50$ & $3.0\times10^{-4}$\\[2pt]

\multicolumn{4}{@{}l}{\textit{(c) Benchmarks}}\\
Benchmark-1 (order, perfect CSI)
& $1.6\times10^{-3}$ & $0.50$ & $0$ / $0.88^{*}$\\
Benchmark-2 (pre-shared key)
& $2.0\times10^{-3}$ & $0.50$ & $1.6\times10^{-3}$\\
\hline
\end{tabular}

\vspace{2pt}
{\raggedright\scriptsize $^{*}$Imperfect CSI\par}
\end{table}

\begin{table*}[!t]

\centering
\caption{{Analytical comparison of computational
complexity and public signaling overhead for the proposed scheme
and benchmarks.}}
\label{tab:practical_cost}
\footnotesize
\setlength{\tabcolsep}{3pt}
\renewcommand{\arraystretch}{1.00}
\begin{tabular}{>{\raggedright\arraybackslash}p{0.18\textwidth}>{\centering\arraybackslash}p{0.15\textwidth}>{\centering\arraybackslash}p{0.17\textwidth}>{\raggedright\arraybackslash}p{0.24\textwidth}>{\raggedright\arraybackslash}p{0.19\textwidth}}
\hline
\textbf{Processing step} & \textbf{RM} & \textbf{RA} & \textbf{Other operations} & \textbf{Public payload}\\
\hline
\multicolumn{5}{l}{\textit{Conventional OFDM processing: per terminal}}\\
FFT/IFFT (one transform)
& $2N\log_2N+2N$ $=2048$ & $3N\log_2N=2688$
& Radix-2 butterflies; unitary scaling & None\\
MMSE equalization (Rx, per OFDM symbol), \eqref{eq:mmse_coef}
& $6N=768$
& $4N=512$
& $2N=256$ real divisions; conjugation; memory access.
& None\\
\hline
\multicolumn{5}{l}{\textit{Proposed waveform operations: per OFDM symbol, per terminal}}\\
P-WHT
& $2N=256$ & $2N\log_2N=1792$
& Index permutations & None\\
Subcarrier permutation
& $0$ & $0$
& Reorder $N=128$ subcarrier values & None\\
\hline
\multicolumn{5}{l}{\textit{CSI-based seed extraction: per seed generation attempt, per terminal}}\\
Channel estimation$^{*}$\cite{Channel_Coleri}
& Impl. & Impl.
& Depends on the estimator
& $N_p=128$ probed subcarriers/direction\\

{CSI preprocessing }
& {$0$} & $4N_p-W-3=500$
& {Running sums}
& {None}\\

Phase extraction and unwrapping
& $0$ & $\leq 3(N_p-1)=381$
& 128 phase evaluations; $\leq2(N_p-1)=254$ comparisons
& None\\

LS phase correction
& $2N_p+1=257$ & $5N_p-1=639$
& 2 divisions; precomputed constants
& None\\

Sparse phase differences
& $0$ & $N_d=1017$
& Read selected phase pairs
& None\\

{Quantization}
& {$0$} & {$1$}
& {Comparisons \& shifts}
& None\\

{Reliability scores (Bob)}
& {$N_b=1008$} & {$N_p+N_b=1136$}
& {Comparisons}
& None\\

{Reconciliation and Chase decoding}
& {$0$} & {$\leq 3\cdot2^{p}M_c=3072$ }
& {Table look-ups;}
& {$(n_c-k_c)M_c=288$ bits}\\

Privacy amplification
& $0$ & $0$
& XOR, AND, NOT, rotations & None\\

\hline

\multicolumn{5}{l}{\textit{Seed control: once per accepted seed, per terminal}}\\
ASCON-XOF
& $0$ & $0$
& Bitwise logic and rotations
& None\\
Fisher-Yates 
& $0$ & $0$
& $3(N-1)=381$ shuffle steps; rejection sampling and modulo
& None\\

\hline

\multicolumn{5}{l}{\textit{Benchmark-1: subcarrier sorting and XOR~\cite{XOR_BenchMark_8689193}}}\\
Channel-gain sorting (per CSI update)
& $2N=256$ & $N=128$
& $\leq N\log_2N-N+1=769$ comparisons 
& Pilots (length unspecified)\\
XOR and reordering (per OFDM symbol)
& $0$ & $0$
& $N\log_2(M)/2=128$ bit XORs; reorder $N=128$ subcarrier values
& None\\

\hline

\multicolumn{5}{l}{\textit{Benchmark-2: Encrypted-OFDM~\cite{Encrypted_OFDM_Mohammed_2024}; per OFDM symbol}}\\
Tx: permutation and phase rotation
& $4N=512$ & $2N=256$
& Reorder $N$ time samples; apply $N$ phase factors
& None\\
Rx: waveform recovery
& $4N\log_2N+8N=4608$
& $6N\log_2N+2N=5632$
& Extra IFFT/FFT; inverse phase rotation and reordering
& None\\

\hline
\end{tabular}

\par\smallskip
\begin{minipage}{0.99\textwidth}
\footnotesize$^{*}$Impl.: implementation dependent; reuses the channel estimates of conventional OFDM, with no extra arithmetic.

\end{minipage}

\end{table*}

{Table~\ref{tab:rel_sec} compares reliability and security at $25$~dB for the configurations of Fig.~\ref{fig:ber_vs_snr_v2}, a fixed (public) WHT, and the benchmarks against an Eve at $\psi=0$ who estimates the secret. The fixed WHT has the reliability of P-WHT, but, as in baseline OFDM, Eve\textquotesingle s BER equals Bob\textquotesingle s and the SOP at $R_s=1$~bit/s/Hz is $0.84$ and $0.75$; the SNR savings in Fig.~\ref{fig:ber_benchmarks} are therefore a reliability gain of WHT spreading , not a secrecy gain. Every configuration with a secret, including the benchmarks, gives an Eve BER of $0.5$ and outages occur only when Eve recovers the seed or Bob's own rate falls below $R_s$; the schemes differ only in their secret. Benchmark-1 sorts the subcarriers by the Alice-Bob channel gain and sends half of the bits on the stronger subcarriers and their XOR combinations on the weaker ones; its secret is the sorting order, assumed perfectly known at both ends. Benchmark-2 permutes the time-domain samples after the IFFT and applies key-controlled phase factors; its secret is a pre-shared key, independent of $\psi$. The proposed scheme extracts its seed from the noisy CSI through the IR of Section~\ref{sec:PLS_scheme}-\ref{ssec:CSI_seed} and charges the public syndrome bits against the seed entropy (Section~\ref{sec:Perf}-\ref{ssec:keyspace_security}); a correlated Eve is treated in Table~\ref{tab:corr_eve} and Fig.~\ref{fig:sop_corr}.}

\begin{figure}[!t]
    \centering
    \includegraphics[width=0.48\textwidth]{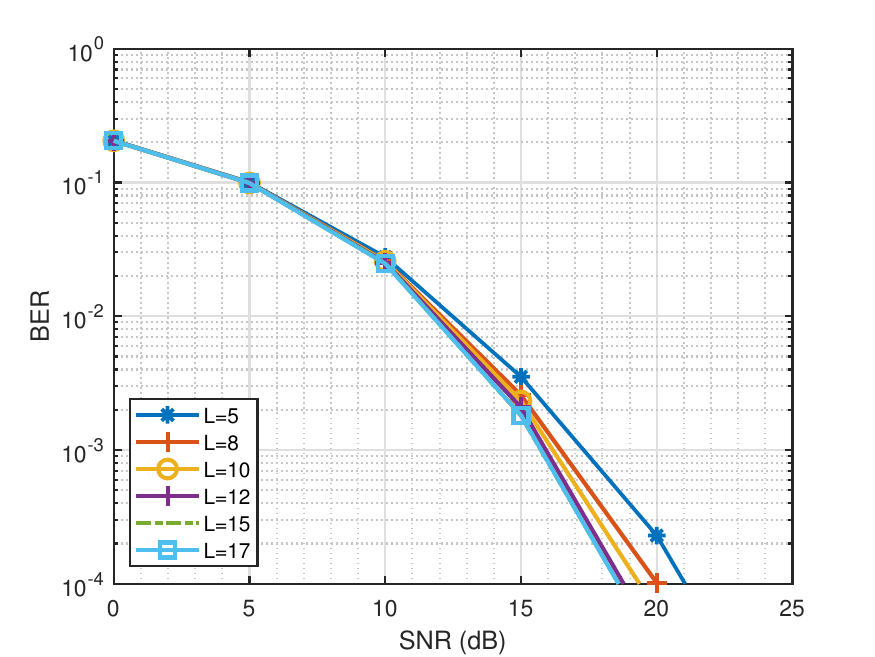}
    \caption{BER vs. SNR of the proposed scheme under multiple tap configurations.}
    \label{fig:ber_vs_snr_Taps}
\end{figure}

Fig.~\ref{fig:ber_vs_snr_Taps} characterizes the BER sensitivity of the proposed scheme to the number of channel taps ($L$). Increasing $L$ from $5$ to $15$ provides a consistent BER reduction across the considered SNR range, with diminishing returns beyond $L\!\approx\!15$ (e.g., at 15~dB: $1.81\!\times\!10^{-3}$ for $L{=}15$ versus $1.82\!\times\!10^{-3}$ for $L{=}17$). In terms of SNR efficiency, the required SNR to achieve $\mathrm{BER}=10^{-3}$ decreases from 17.31~dB ($L{=}5$) to 15.74~dB ($L{=}15$), corresponding to a gain of approximately 1.57~dB; for $\mathrm{BER}=10^{-4}$ the reduction is from 21.04~dB to 18.60~dB, yielding a gain of about 2.44~dB. These trends follow from frequency diversity: richer, sufficiently uncorrelated multipath strengthens the gain of P-WHT spreading with MMSE equalization, which saturates beyond $L\approx15$ for the considered FFT size and channel model; moreover, $L\!\le\!L_{\mathrm{cp}}$ is required to avoid ISI.

\subsection{COMPUTATIONAL COMPLEXITY}
\label{ssec:complexity_security}

{Table~\ref{tab:practical_cost} provides the detailed analytical
complexity in terms of real multiplications (RMs), real additions (RAs), other implementation operations, and
public signaling. The proposed waveform processing preserves the
$\mathcal{O}(N\log_2N)$ complexity order of conventional OFDM, since
P-WHT is implemented using fast real-valued butterfly operations with
explicit normalization, while the permutation stages require only index
reordering. Per OFDM symbol, P-WHT adds only $256$ RMs and $1792$ RAs, compared with $4608$ RMs and $5632$ RAs for the extra IFFT/FFT of Benchmark-2, while Benchmark-1 adds only XOR and reordering. The seed extraction uses only real-valued operations, comparisons, and table look-ups, and runs once per seed generation attempt rather than per OFDM symbol; hence, the proposed scheme remains lightweight.

\begin{table*}[!t]

\centering
\caption{{Comparison of arithmetic workload, processing time, and memory cost.}}
\label{tab:impl_cost}
\footnotesize
\renewcommand{\arraystretch}{1.15}
\setlength{\tabcolsep}{6pt}

\begin{tabular*}{0.98\textwidth}
{@{\extracolsep{\fill}}lcccc@{}}
\hline
\raisebox{0.8ex}{\textbf{Scheme}}
&
\shortstack{\textbf{Normalized arithmetic}\\\textbf{workload}}
&
\shortstack{\textbf{Data-processing time}\\{($\mu$s/symbol)}}
&
\shortstack{\textbf{Configuration time}\\{(ms)}}
&
\shortstack{\textbf{Memory cost}\\{(KiB$^{*}$/terminal)}}\\
\hline

Conventional OFDM & 1.00 & 46.0 & --    & 0.00\\
Proposed           & 1.38 & 75.0 & 6.3  & 0.75\\
Benchmark-1        & 1.00 & 52.2 & 0.034 & 0.25\\
Benchmark-2        & 2.02 & 88.1 & 0.012 & 2.25\\

\hline
\end{tabular*}

\par\smallskip
\begin{minipage}{0.98\textwidth}
\footnotesize$^{*}$$1$~KiB $=1024$ bytes.
\end{minipage}
\end{table*}

Table~\ref{tab:impl_cost} complements this analysis with software-level
implementation results{, obtained in MATLAB R2024b on an Intel Core
i7-1355U processor}. The proposed scheme has a normalized arithmetic
workload of $1.38$, compared with $1.00$ for conventional OFDM and
Benchmark-1 and $2.02$ for Benchmark-2{, where the workload is the
number of RMs and RAs per Tx-Rx symbol pair in Table~\ref{tab:practical_cost}
divided by that of conventional OFDM}. Its measured data-processing
time is $75.0~\mu$s per Tx-Rx symbol pair, which is lower than the
$88.1~\mu$s required by Benchmark-2, while Benchmark-1 has the lowest
additional recurring cost. {Energy consumption and gate complexity
require a hardware implementation and are left for future work.}

The configuration time is measured separately because it is
{incurred only when a new CSI- or key-dependent control state is
generated, not for every OFDM symbol}. For the proposed scheme, this stage includes the
post-CSI seed generation chain. At $20$~dB SNR with $W=9$ and $p=6$, Alice and Bob
obtained matching seeds in {$3{,}898$} of the $5{,}500$ simulated attempts.
Accounting for all attempts gives {$6.3$}~ms per successful seed refresh (total processing time of Alice and Bob). The corresponding configuration times are
$0.034$~ms and $0.012$~ms for Benchmark-1 and Benchmark-2, respectively.
The higher setup time of the proposed scheme reflects CSI processing
and shared seed generation. Benchmark-1 computes channel gains and sorts
subcarriers using perfect CSI, while Benchmark-2 prepares permutation
indices and phase factors from an existing shared key.

The memory cost for stored control data is $0.75$~KiB per terminal
for the proposed scheme, compared with $0.25$~KiB for Benchmark-1
and $2.25$~KiB for Benchmark-2.  In the evaluated implementation,
the proposed scheme also requires fewer waveform arithmetic operations
and less processing time than Benchmark-2. Although Benchmark-1 has
a lower recurring cost, the proposed scheme achieves the same BER
at a lower SNR (Fig.~\ref{fig:ber_benchmarks}), supporting a favorable
tradeoff between reliability and computational cost.

}

\begin{table*}[!t]

\centering
\caption{Seed generation overhead and net spectral efficiency.}
\label{tab:seed_overhead}
\footnotesize
\setlength{\tabcolsep}{4pt}
\renewcommand{\arraystretch}{1.15}
\begin{tabular*}{0.98\textwidth}{@{\extracolsep{\fill}}ccccccccc@{}}
\hline
\shortstack{\textbf{CSI SNR}\\(dB)} &
\shortstack{\textbf{Block success}\\(\%)} &
\shortstack{\textbf{Trial success}\\(\%)} &
\multicolumn{2}{c}{\shortstack{\textbf{Public payload}\\(bits)}} &
\shortstack{\textbf{Setup overhead}\\($N_{\mathrm{oh}}$)} &
\multicolumn{3}{c}{$\eta_{\mathrm{net}}$ (bits/s/Hz)}\\
\cline{4-5}\cline{7-9}
& & & {Per block} & {Per trial} & & {$N_{\mathrm{use}}=10^{2}$} & {$10^{3}$} & {$10^{5}$}\\
\hline
20 & {88.55} & {70.87} & {18} & {288} & {14.11} & {1.402} & {1.578} & {1.600}\\
25 & {95.57} & {90.35} & {18} & {288} & {11.07} & {1.441} & {1.582} & {1.600}\\
30 & {97.98} & {97.04} & {18} & {288} & {10.31} & {1.451} & {1.584} & {1.600}\\
\hline
\end{tabular*}
\par\smallskip
\begin{minipage}{0.98\textwidth}\footnotesize

\end{minipage}
\end{table*}

{\subsection{SEED ESTABLISHMENT OVERHEAD AND NET SPECTRAL EFFICIENCY}
\label{ssec:seed_overhead}
Seed establishment introduces signaling and processing overhead through
reciprocal channel probing and BCH reconciliation. To quantify this overhead, $5500$ independent
seed generation trials are considered for each CSI SNR value, and the
corresponding results are summarized in Table~\ref{tab:seed_overhead}.
Each trial uses an independent reciprocal fading-channel realization,
observed by Alice and Bob with independent estimation noise. A trial fails if any BCH block is not reconciled, and
the reported overhead statistics account for both successful and failed
trials.

After quantization, Alice sends the public syndrome sequence to Bob.
The raw public payload per trial is given as follows:
\begin{equation}
{B_{\mathrm{pub}}=(n_c-k_c)M_c,}
\label{eq:seed_public_overhead}
\end{equation}
which equals $288$ bits for every trial. Pilot transmissions are counted separately in the setup overhead. Let $N_{\mathrm{oh}}$ denote setup overhead in OFDM symbols per accepted seed: all pilot, control, and guard symbols, including failed trials, divided by the accepted seeds.
In the assumed signaling frame, each trial occupies $10$ OFDM symbols: two pilot
symbols (one per direction), three guard symbols (one after each transmission for
transmit-receive switching), and five symbols for Alice's syndromes. The syndrome
message carries a $32$-bit header and uses rate-$1/2$ binary phase-shift keying (BPSK), which provides $64$
information bits per OFDM symbol. Hence, $N_{\mathrm{oh}}$ equals $10$ divided by the
trial success rate. An authenticated
public channel is assumed, and its overhead is excluded.
For $N_{\mathrm{use}}$ protected data symbols per seed, the net
payload spectral efficiency, accounting for CP, setup overhead,
and additional delays, is given by

\begin{equation}
\eta_{\mathrm{net}}=
\frac{N\log_2 M}{N+L_{\mathrm{cp}}}
\frac{N_{\mathrm{use}}}{N_{\mathrm{use}}+N_{\mathrm{oh}}+T_{\mathrm{delay}}/T_{\mathrm{OFDM}}},
\label{eq:seed_net_efficiency}
\end{equation}
where $T_{\mathrm{OFDM}}$ is the OFDM-symbol duration including CP. $T_{\mathrm{delay}}$ is additional processing and waiting time per accepted seed that postpones data transmission, including failed trials; it is set to zero, assuming that the next seed is generated while data are transmitted under the current seed. Any additional pilot transmissions are included in $N_{\mathrm{oh}}$. For nominal bandwidth $B=(N+L_{\mathrm{cp}})/T_{\mathrm{OFDM}}$, $B\eta_{\mathrm{net}}$ is the payload rate before decoding errors and retransmissions.

At $25$~dB, $95.6\%$ of the blocks and $90.3\%$ of the trials succeed.
With $1000$ protected data symbols per seed,
$\eta_{\mathrm{net}}=1.582$ bits/s/Hz, i.e., $98.9\%$ of the $1.6$ bits/s/Hz of conventional OFDM with the same CP, which involves no seed establishment. For $N_{\mathrm{use}}\geq10^{5}$, the loss is below $0.02\%$ at all
considered SNR values. Under the stated assumptions, longer permitted
seed reuse spreads the setup overhead over more data symbols.

}

\subsection{SECURITY ANALYSIS}
\label{ssec:keyspace_security}

{This subsection examines the security properties and limitations of the proposed framework. SHAKE256 derives a CSI-based shared seed, and ASCON-XOF expands it to control P-WHT spreading and subcarrier permutation. These reversible linear operations provide waveform obfuscation, not conventional encryption. Bob inverts them using the shared seed, while Eve's mismatched seed causes residual interference under the adopted receiver model. SHAKE256 and ASCON-XOF alone do not make the overall scheme cryptographically secure. The secrecy rate and SOP are model-dependent secrecy metrics, whereas Eve's BER reflects her detection degradation, not information-theoretic secrecy.}

\subsubsection{Eavesdropper Detection Analysis}
Following Kerckhoffs' principle, Eve is assumed to know the complete structure of the proposed scheme, including {P-WHT} spreading, subcarrier index permutation, ASCON-XOF, and FY shuffling. 
However, Eve does not know the correct CSI-derived session seed \(\mathbf{k}_{\mathrm{sess}}\), and therefore cannot reconstruct the legitimate seed controlled transformation {$\mathcal{T}(\mathbf{k}_{\mathrm{sess}})=\mathbf{P}_{s}\mathbf{W}_{\mathrm{p}}=\mathbf{P}_{\mathrm{eff}}\hat{\mathbf{W}}\mathbf{P}_{c}$.} 
As shown in \eqref{eq:eve_equivalent_model}--\eqref{eq:eve_mismatched_output}, an incorrect seed causes Eve to apply mismatched estimates of the P-WHT matrix and the subcarrier index permutation; hence, even after equalization with her own channel estimate, she cannot de-spread and de-permute correctly, and the resulting residual interference explains the near-random BER behavior observed for Eve in Fig.~\ref{fig:ber_vs_snr}, where \(\mathrm{BER}_{e}\approx0.5\) across the considered SNR range. 

\begin{figure}[!t]
    \centering
    \includegraphics[width=0.48\textwidth]{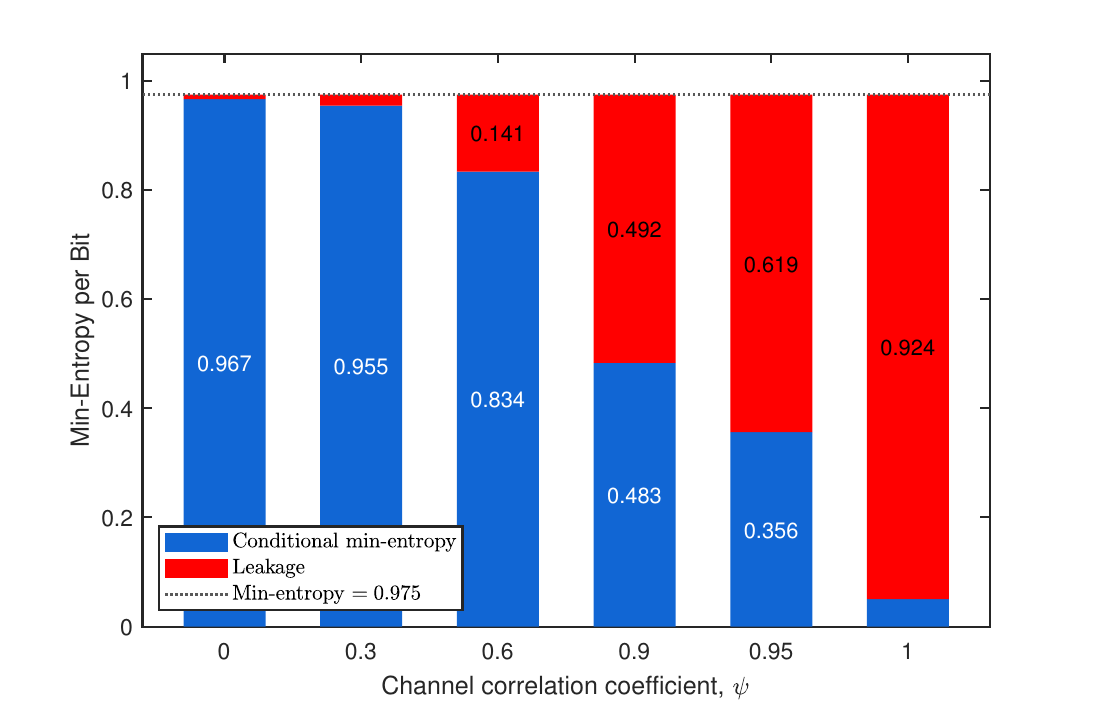}
    \caption{{Evaluation of conditional min-entropy and leakage with a correlated Eve using the F-BLEAU estimator~\cite{F-BLEAU_8835250}. The figure shows average values per bit ($25$~dB, $W=9$).}}
\label{fig:CME}
\end{figure}

{

{\subsubsection{Conditional Min-Entropy and Leakage with a Correlated Eve}
\label{sssec:cme_leakage}
The uncertainty in the reconciled sequence $\hat{\mathbf{b}}$ is characterized by its min-entropy~\cite{BCH_dodis2008fuzzy}} as follows
\begin{equation}
H_{\min}(\hat{\mathbf{b}})=-\log_2\max_{\mathbf{b}}\Pr[\hat{\mathbf{b}}=\mathbf{b}].
\label{eq:min_entropy}
\end{equation}
Given Eve's observation, the average conditional min-entropy is defined as
\begin{equation}
\tilde{H}_{\min}(\hat{\mathbf{b}}\mid\mathbf{b}_{E})=-\log_2\mathbb{E}_{\mathbf{b}_{E}}\Big[\max_{\mathbf{b}}\Pr[\hat{\mathbf{b}}=\mathbf{b}\mid\mathbf{b}_{E}]\Big],
\label{eq:cond_min_entropy}
\end{equation}
where $\mathbf{b}_{E}$ contains Eve's quantized bits at the same $N_b$ positions, obtained by applying the CSI processing and quantization in Section~\ref{sec:PLS_scheme}-\ref{ssec:CSI_seed} to her own CSI estimate.
The leakage is  quantified as $H_{\min}(\hat{\mathbf{b}})-\tilde{H}_{\min}(\hat{\mathbf{b}}\mid\mathbf{b}_{E})$. After reconciliation, the seed length is bounded by~\cite[Eq.~(6)]{Condition_Entropy_Smart_10268383},~\cite[Lemma~2.2(b)]{BCH_dodis2008fuzzy}
\begin{equation}
L_s\leq\tilde{H}_{\min}(\hat{\mathbf{b}}\mid\mathbf{b}_{E})-|\mathcal{P}_{\mathrm{pub}}|,
\label{eq:seed_length_bound}
\end{equation}
where $\mathcal{P}_{\mathrm{pub}}$ denotes the public information of a seed, i.e., the $B_{\mathrm{pub}}=288$ syndrome bits in~\eqref{eq:seed_public_overhead}. As in~\cite{Condition_Entropy_Smart_10268383}, these quantities are estimated at the input of the reconciliation decoder by the F-BLEAU estimator~\cite{F-BLEAU_8835250}, under the correlated Eve model of Section~\ref{sec:SystemModel}. The resulting average values per bit are given in Fig.~\ref{fig:CME}.

For $\psi=0$, Eve's channel is independent of Bob's, and the small leakage of $0.008$~bit per bit is the estimation error. The leakage increases with $\psi$ and reaches $0.92$~bit per bit at $\psi=1$, where Eve observes the legitimate channel. With the per-bit values in Fig.~\ref{fig:CME} and $N_b=1008$ bits, the right-hand side of~\eqref{eq:seed_length_bound} is approximately $686$, $674$, and $552$~bits for $\psi=0$, $0.3$, and $0.6$, respectively, all exceeding $L_s=256$. For $\psi=0.9$ and $0.95$, it reduces to $199$ and $71$~bits, and for $\psi=1$, no secret bits remain. At lower SNR, where fewer blocks are reconciled, the per-bit values and the bound must be re-evaluated before $L_s=256$ is used. 

}

\begin{figure}[!t]
    \centering
    \includegraphics[width=0.45\textwidth]{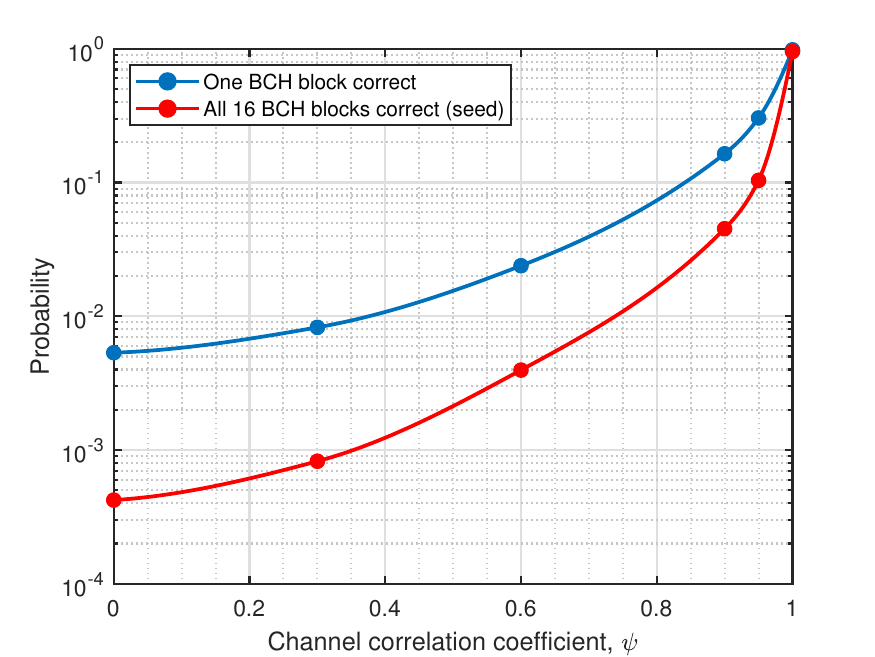}
    \caption{{Probability that one and that all $M_c=16$ BCH blocks of Eve are correct, i.e., $1-P_{\mathrm{mis}}$, versus $\psi$ .}}
\label{fig:corr_blocks}
\end{figure}

\begin{table*}[!t]

\centering
\caption{{Seed generation per trial and data transmission per accepted seed versus $\psi$.}}
\label{tab:corr_eve}
\footnotesize
\renewcommand{\arraystretch}{1.15}
\setlength{\tabcolsep}{3pt}
\begin{tabular*}{0.98\textwidth}{@{\extracolsep{\fill}}ccccccccc@{}}
\hline
& & \multicolumn{3}{c}{\textbf{Seed generation (per trial)}} & \multicolumn{4}{c}{\textbf{Data reception (per accepted seed)}}\\
\cline{3-5}\cline{6-9}
\multirow{2}{*}{\textbf{Receiver}} & \multirow{2}{*}{$\bm{\psi}$} &
\multirow{2}{*}{\begin{tabular}[c]{@{}c@{}}\textbf{Bits different from}\\\textbf{Alice's before IR} (\%)\end{tabular}} &
\multicolumn{2}{c}{\textbf{Correct seed} (\%)} &
\multicolumn{2}{c}{\textbf{BER}} & \multicolumn{2}{c}{\textbf{SOP}}\\
\cline{4-5}\cline{6-7}\cline{8-9}
& & & All trials & Bob's successful trials & Seed-aware & Estimated seed & Seed-aware & Estimated seed\\
\hline
Bob & -- & $3.3$ & $90.5$ & $100$ & \multicolumn{2}{c}{$2.9\times10^{-6}$} & \multicolumn{2}{c}{--}\\
\hline
\multirow{6}{*}{Eve} & $0$ & $49.8$ & $0.04$ & $0.04$ & $9.9\times10^{-6}$ & $0.500$ & $0.732$ & $3.0\times10^{-4}$\\
 & $0.3$ & $48.6$ & $0.08$ & $0.08$ & $8.2\times10^{-6}$ & $0.499$ & $0.732$ & $6.0\times10^{-4}$\\
 & $0.6$ & $44.0$ & $0.36$ & $0.40$ & $7.9\times10^{-6}$ & $0.498$ & $0.751$ & $3.2\times10^{-3}$\\
 & $0.9$ & $28.6$ & $4.1$ & $4.5$ & $5.9\times10^{-6}$ & $0.477$ & $0.820$ & $0.041$\\
 & $0.95$ & $21.9$ & $9.5$ & $10.4$ & $6.0\times10^{-6}$ & $0.448$ & $0.868$ & $0.098$\\
 & $1$ & $3.3$ & $90.5$ & $95.4$ & $3.1\times10^{-6}$ & $0.023$ & $1.000$ & $0.954$\\
\hline
\end{tabular*}
\end{table*}

\begin{figure}[!t]
    \centering
    \includegraphics[width=0.48\textwidth]{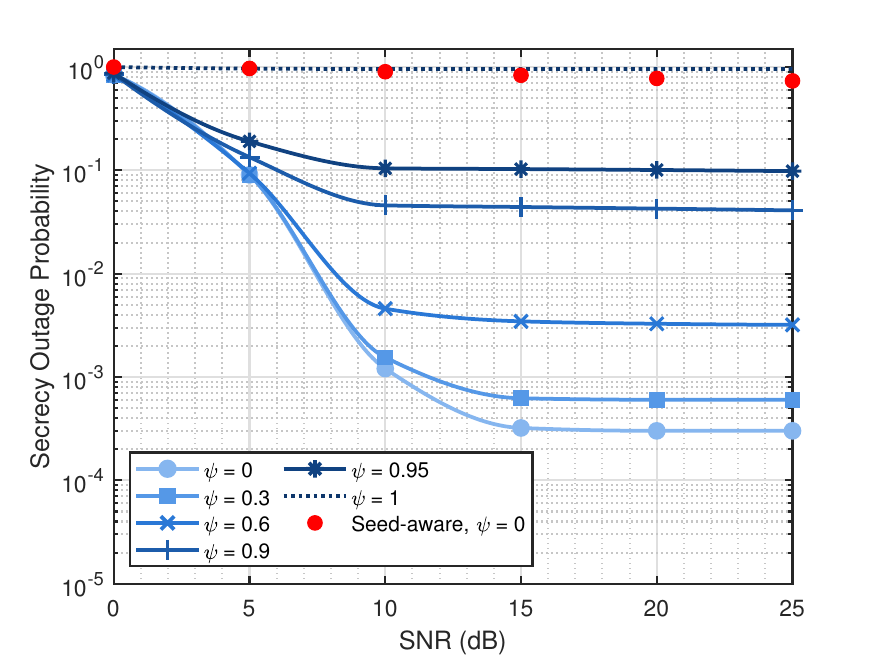}
    \caption{{SOP versus SNR for $R_s=1$ bits/s/Hz with Eve's estimated seed $\mathbf{k}_{E}$ for each $\psi$ and with a seed-aware Eve for $\psi=0$.}}
\label{fig:sop_corr}
\end{figure}

{\subsubsection{Seed Recovery, BER, and SOP with a Correlated Eve}
\label{sssec:corr_eve}

In this subsection, we consider an Eve with full knowledge of the protocol under Kerckhoffs' principle. Eve applies the seed extraction of Section~\ref{sec:PLS_scheme}-\ref{ssec:CSI_seed} to her own CSI estimate and Alice's public syndromes, which yields her estimated seed $\mathbf{k}_{E}$. Since $\mathbf{k}_{E}=\mathbf{k}_{\mathrm{sess}}$ only if all $M_c$ BCH blocks are correct, her seed mismatch probability is $P_{\mathrm{mis}}=\Pr[\mathbf{k}_{E}\neq\mathbf{k}_{\mathrm{sess}}]$.  Each accepted seed protects one data session, in which Eve uses one-tap MMSE equalization over $\mathbf{h}_{ae}$ in two cases: as a seed-aware Eve, who knows $\mathbf{k}_{\mathrm{sess}}$, which isolates the channel effect, and with her estimated seed $\mathbf{k}_{E}$, which gives the actual performance. Table~\ref{tab:corr_eve} and Fig.~\ref{fig:corr_blocks} give the results at $25$~dB for the parameters of Table~\ref{tab:SimMetrics}.

As seen from Table~\ref{tab:corr_eve}, for $\psi\leq0.95$, $22\%$ to $50\%$ of Eve's quantized bits differ from Alice's before IR, whereas only $3.3\%$ of Bob's bits do. Hence, Eve rarely obtains all $M_c$ BCH blocks correctly as shown in Fig.~\ref{fig:corr_blocks}, and for $\psi\leq0.6$, she obtains the seed in at most $0.4\%$ of Bob's successful trials. Moreover, since a single wrong bit changes the SHAKE256 output, a partially correct sequence gives Eve no advantage. In data transmission, a wrong seed yields a BER of $0.5$ and no outage for every $\psi$, whereas a seed-aware Eve has a BER below $10^{-5}$ and an SOP that increases from $0.73$ to $1$ with $\psi$. Hence, with her estimated seed, Eve's BER is approximately $0.5P_{\mathrm{mis}}$, i.e., close to $0.5$, and her SOP does not exceed $3.2\times10^{-3}$ for $\psi\leq0.6$. For $\psi=1$, Eve observes Bob's channel and obtains the seed in $90.5\%$ of all trials, as Bob does. However, her seed is still wrong in $4.6\%$ of Bob's successful trials, in which Bob's seed is always correct; hence, her estimated-seed BER is $0.5\times0.046\approx0.023$, whereas Bob's BER is $2.9\times10^{-6}$. {Fig.~\ref{fig:sop_corr} shows the SOP versus SNR for seeds generated at $25$~dB. With her estimated seed, Eve's SOP decreases with SNR and levels off from $15$~dB at $3.0\times10^{-4}$ for $\psi=0$ and $0.954$ for $\psi=1$, since outages then occur mainly when she recovers the seed. In contrast, a seed-aware Eve has an SOP above $0.73$ at every SNR, even for $\psi=0$; i.e., a low SOP requires a wrong seed at Eve.} Therefore, the protection relies on a sufficiently decorrelated Alice-Eve channel.

}

\subsubsection{Seed-Controlled Transformation Space and Brute-Force Attack}
The row, column, and subcarrier index permutations produce a nominal transformation family whose size is upper-bounded by
{\begin{equation}
|\mathcal{T}_{\max}|
\leq
\min\!\left\{2^{L_s},(N!)^2\right\}.
\label{eq:nominal_transformation_space_security}
\end{equation}}

Since all streams derive deterministically from the same CSI-derived
seed, they add no entropy beyond the seed, and this bound should not
be interpreted as the effective cryptographic key space.
Accordingly, the effective uncertainty is bounded by
\begin{equation}
H\!\left(\mathcal{T}\right)
\leq
H\!\left(\mathbf{k}_{\mathrm{sess}}\right)
 .
\label{eq:transformation_entropy_bound_security}
\end{equation}
Similarly, the worst-case uncertainty is characterized by the min-entropy as under:
\begin{equation}
H_{\min}\!\left(\mathcal{T}\right)
\leq
H_{\min}\!\left(\mathbf{k}_{\mathrm{sess}}\right)
=
-\log_2
\left(
\max_{\mathbf{k}}
\Pr\!\left[
\mathbf{k}_{\mathrm{sess}}=\mathbf{k}
\right]
\right).
\label{eq:seed_min_entropy}
\end{equation}

Let \(\mathcal{P}_{\mathrm{pub}}\) denote the public syndromes in~\eqref{eq:seed_public_overhead}, i.e., $B_{\mathrm{pub}}=288$ bits per seed.
The usable seed uncertainty after public discussion{, i.e., given Eve's view $(\mathcal{P}_{\mathrm{pub}},\mathbf{b}_{E})$,} is characterized as following:
\begin{equation}
\begin{aligned}
&{\tilde{H}_{\min}\!\left(\mathcal{T}\mid\mathcal{P}_{\mathrm{pub}},\mathbf{b}_{E}\right)
\leq
\tilde{H}_{\min}\!\left(\mathbf{k}_{\mathrm{sess}}\mid\mathcal{P}_{\mathrm{pub}},\mathbf{b}_{E}\right)}\\
&\quad\leq
\min
\left\{
L_s,\,
{\tilde{H}_{\min}}\!\left(
\hat{\mathbf{b}}
\mid
\mathcal{P}_{\mathrm{pub}},\mathbf{b}_{E}
\right)
\right\},
\end{aligned}
\label{eq:usable_seed_entropy_bound_security}
\end{equation}
where \(\hat{\mathbf{b}}\) is the reconciled CSI-derived bit sequence.
{For one seed guess {by Eve}, the success probability, denoted by $P_{\mathrm{BF}}$, is bounded by}
\begin{equation}
P_{\mathrm{BF}}
\leq
2^{{-\tilde{H}_{\min}(\mathbf{k}_{\mathrm{sess}}\mid\mathcal{P}_{\mathrm{pub}},\mathbf{b}_{E})}}.
\label{eq:bruteforce_probability_security}
\end{equation}
For an ideal uniformly distributed \(L_s\)-bit session seed {that is independent of Eve's view}, this becomes
\(P_{\mathrm{BF}}=2^{-L_s}\). 
In this work, \(L_s=256\); hence, under the ideal uniform-seed assumption,
\[
P_{\mathrm{BF}}=2^{-256}\approx 8.64\times10^{-78}.
\]
{This single-guess probability is not a bound on exhaustive-search success or a claim of 256-bit security. The }{P-WHT} and subcarrier index permutations {define a family of seed-controlled linear transformations}.

\subsubsection{Known-Plaintext Discussion}
In a known-plaintext scenario, Eve may observe some transmitted symbols and their corresponding received waveform. 
For a fixed reused seed, such observations could help Eve estimate the underlying transformation. 
To mitigate this risk, the proposed scheme derives \(\mathbf{k}_{\mathrm{sess}}\) from reciprocal CSI and includes the coherence block index \(n_{\mathrm{blk}}\) in the PA input, thereby {yielding a distinct seed for each probed coherence block}. 
Moreover, ASCON-XOF uses separate operation identifiers for row, column, and subcarrier permutations, preventing direct reuse of the same pseudorandom stream across different transformation stages. 
{These measures limit reuse across coherence blocks but do not establish resistance to transformation recovery from known plaintext within a block. Since $\mathbf{P}_{s}\mathbf{W}_{\mathrm{p}}$ is fixed within a coherence block, Eve may estimate it from $N$ known symbol vectors by solving a linear system, or jointly with unknown symbols over several OFDM symbols, e.g., by list detection. The evaluation of such receivers is left for future work.}

Unlike Benchmark-1, which relies on channel-based subcarrier sorting and XOR processing, and Benchmark-2, which requires a pre-shared key for time-domain scrambling, the proposed scheme derives its seed from reciprocal CSI and adds no CMs beyond the baseline OFDM chain; neither the bound in~\eqref{eq:nominal_transformation_space_security} nor the seed length establishes attack resistance.
\section{CONCLUSION}
\label{sec:Conclusion}

In this paper, a lightweight PLS-enhanced OFDM transceiver has been proposed for resource constrained IoT systems. The proposed scheme integrates CSI-based session seed extraction with seed-controlled P-WHT spreading and subcarrier index permutation. The post-equalization SINRs of Bob and Eve have been derived, and the average BEP of $M$-QAM and the SOP have been evaluated. Under a passive Eve model and the Rayleigh SISO-OFDM setting, computer simulations have shown that Bob achieves a BER gain over conventional OFDM and the benchmark schemes, whereas Eve exhibits a near-random BER under seed mismatch. The reliability of seed generation under imperfect CSI and the statistical randomness of the reconciled bits have been verified. For a correlated Eve, it has been shown that the protection depends on the decorrelation of the Alice-Eve channel. The proposed scheme preserves the $\mathcal{O}(N\log_2 N)$ complexity order of conventional OFDM, and its lightweight operation has been demonstrated in terms of processing time, memory, and seed establishment overhead. Our future work will focus on multiple-input multiple-output (MIMO) OFDM, more sophisticated Eve receivers, coded transmission, adaptive modulation, and hardware prototyping.

\color{black}
\bibliography{Bibliography-PLS}
\bibliographystyle{ieeetr}

\end{document}